\documentclass[twocolumn,secnumarabic,times,amssymb, nobibnotes, aps, prd,reprint,superscriptaddress]{revtex4-2}
\usepackage{graphicx}
\usepackage{dcolumn}
\usepackage{bm}
\usepackage{makecell}
\usepackage{mathrsfs}
\usepackage{amsmath}
\usepackage{epstopdf}
\usepackage{geometry}
\usepackage{subfig}
\usepackage{ragged2e}
\usepackage[colorlinks,linkcolor=blue,linktocpage,anchorcolor=blue,citecolor=blue,bookmarksnumbered]{hyperref}

\begin{document}

\title{Critical spectral scaling of degenerate and nondegenerate Akhmediev breathers in a vector Lakshmanan-Porsezian-Daniel equation}%

\author{Zhaohua Li}
\affiliation{
 School of Mathematics, North University of China, Taiyuan, Shanxi 030051, PR China}
\affiliation{School of Information and Communication Engineering, North University of China, Taiyuan, Shanxi 030051, PR China}

\author{Zhonglong Zhao}
\email{zhaozlhit@163.com, zhaozl@nuc.edu.cn}
\affiliation{
 School of Mathematics, North University of China, Taiyuan, Shanxi 030051, PR China}
\affiliation{School of Information and Communication Engineering, North University of China, Taiyuan, Shanxi 030051, PR China}

\date{\today}

\begin{abstract}
We investigate the degenerate and nondegenerate Akhmediev breathers of the focusing vector Lakshmanan-Porsezian-Daniel equation and their physical spectral dynamics under fourth-order effects. The breather solutions are constructed by the Darboux transformation, and the two branches are characterized through the organization of the associated characteristic modes. Analytical Fourier spectra are then derived, allowing the carrier and individual sidebands to be resolved explicitly. We find that the degenerate branch exhibits a component-sideband mirror symmetry, whereas this spectral correspondence is broken in the nondegenerate regime. The fourth-order coefficient is shown to control the spectral evolution through an effective temporal factor, leading to pronounced spectral slowing near a critical parameter value. The characteristic peak time exhibits an inverse scaling with the effective evolution rate. After rescaling the evolution time, spectra obtained for different fourth-order coefficients collapse onto common master curves. The present results provide a spectral perspective for understanding how higher-order effects regulate the internal dynamics of multicomponent breathers and may offer useful insights into related nonlinear wave systems.

\begin{description}
\item[PACS numbers] 05.45.Yv, 02.30.Jr, 02.30.Ik.
\end{description}
\end{abstract}
\maketitle

\section{Introduction}
Modulation instability (MI) is a fundamental mechanism underlying the formation of coherent structures in nonlinear dispersive systems \cite{Benjamin-1967,Akhmediev-1986}. It describes the growth of weak perturbations on a finite-amplitude background and appears in many physical settings, including nonlinear optics, hydrodynamics, plasma waves, and multicomponent quantum fluids \cite{Dudley-2006,Dudley-2009}. As MI develops into the nonlinear stage, an initially weak modulation can evolve into strongly localized wave patterns and subsequently undergo recurrence \cite{Zakharov-2013,Biondini-2016,Kraych-2019}. Breathers provide exact descriptions of such processes. Among them, Akhmediev breathers (ABs) are representative localized structures \cite{Akhmediev-2009}. They are periodic in one coordinate and localized in the other, and therefore capture the growth and decay of a periodic modulation on a continuous-wave background. Since the early studies of Akhmediev and co-workers, ABs have been closely connected with Fermi-Pasta-Ulam recurrence \cite{Mussot-2014,Pierangeli-2018}, extreme-wave formation, nonlinear pulse compression, and modulation-instability dynamics \cite{Soto-Crespo-2016,Bao-2016,Conforti-2020}. Their relevance has also been demonstrated in optical and hydrodynamic experiments \cite{Kibler-2010,Chabchoub-2011}. These developments have established ABs as useful prototypes for understanding strongly nonlinear wave evolution.

The periodic nature of an AB also gives rise to a characteristic physical spectrum. It consists of a central carrier and a sequence of discrete sidebands separated by the modulation frequency \cite{Hammani-2011}. During the breather evolution, energy is redistributed among these spectral modes, so that the frequency domain provides information complementary to the conventional spatiotemporal profile. More detailed information becomes available when the spectrum is treated analytically. Fourier-series expansions allow the carrier and individual sideband orders to be followed separately throughout the evolution \cite{LiuWu-2021,ChenLiu-2021}. This makes it possible to distinguish positive and negative sidebands, as well as component-resolved and total spectral responses \cite{CheChen-2022,ChenLiu-2024}. Such analyses have revealed asymmetric sideband evolution and nontrivial spectral redistribution in several localized-wave systems \cite{Wang-2024,LiuChe-2024}. The physical spectrum therefore provides not only a representation of frequency broadening, but also a sensitive probe of the internal structure of nonlinear localized states \cite{ChenXu-2026}. This issue becomes particularly important in vector systems \cite{Ramakrishnan-2020,Chen-2015}. In scalar systems, spectral broadening, sideband growth, and recurrence have been widely studied in connection with MI \cite{Baronio-2012,LingGuo-2014}. Compared with scalar models, multicomponent systems possess additional internal degrees of freedom arising from nonlinear coupling, polarization, distinct background wave numbers, and multiple instability branches \cite{Stalin-2019}. As a result, several characteristic modes may contribute simultaneously to a single localized structure. The Manakov system has provided a basic integrable framework for studying these effects \cite{Manakov-1974}. Besides conventional vector solitons and breathers, it supports a variety of localized states that have no direct scalar analogue \cite{QinZhao-2019,LiuPD-2022}. The discovery of nondegenerate vector solitons further broadened this picture by introducing localized states associated with distinct characteristic wave numbers \cite{LiuCPL-2022,ChenPD-2022}. This concept was subsequently extended to rogue waves, Akhmediev breathers, Kuznetsov-Ma solitons, and related localized structures \cite{WangPRE-2025,QinCao-2026,LiuZhang-2026}. Their existence conditions, excitation mechanisms, and MI characteristics have been studied from different perspectives \cite{ChenPRA-2023,LiuPRL-2024}. More recently, wave-mode and wave-component analyses have provided complementary descriptions of degenerate and nondegenerate states \cite{PanNon-2024}. These studies indicate that the distinction between the two branches is closely related to the way in which their constituent modes are organized and combined \cite{LingPRE-2017,ZhaoXin-2014}. Such modal differences can naturally be expected to leave corresponding signatures in the physical spectrum.

Higher-order effects introduce an additional level of complexity \cite{Hirota-1973}. The standard nonlinear Schr\"{o}dinger and Manakov models are most appropriate when higher-order dispersive and nonlinear corrections are weak \cite{Guo-2012,ChenSong-2013,LiuState-2015}. For ultrashort pulses or more strongly dispersive regimes, additional terms become important \cite{Chowdury-2015,LW_2016}. Third- and fourth-order dispersion, self-steepening, delayed nonlinear response, and higher-order nonlinearities can modify propagation velocities, instability bands, localization properties, and transitions between different nonlinear-wave states \cite{ChenFundamental-2020}. Integrable higher-order models are useful in this context because they preserve exact analytical structures while incorporating additional physical mechanisms \cite{LiuFormation-2023}. The Hirota equation and its vector generalizations provide typical examples \cite{SunRogue-2024}. In such systems, higher-order terms can reshape the MI landscape, alter the evolution of localized waves, and modify their spectral distributions \cite{LiAP-2013}. Their influence is reflected not only in sideband amplitudes and spectral asymmetry, but also in the overall temporal development of the spectrum. This suggests that the role of a higher-order parameter should be examined from two complementary viewpoints: how it redistributes spectral energy and how it changes the characteristic rate of spectral evolution.

The Lakshmanan-Porsezian-Daniel (LPD) hierarchy provides a natural setting for investigating these fourth-order effects \cite{Lakshmanan-1988}. Its vector extension combines multicomponent nonlinear coupling with an integrable fourth-order flow \cite{YeHou-2020}. Recent studies of vector Lakshmanan-Porsezian-Daniel (vLPD) equations have considered modulation instability, vector Akhmediev breathers, superregular breathers, and higher-order-induced changes in their dynamical states \cite{DongTian-2021,HanYe-2025}. These results show that the fourth-order contribution can influence the evolution of vector localized waves \cite{ZhangHan-2026}. The governing equation under consideration reads as follows
\begin{equation}\label{VLPD}
\begin{split}
&{\rm{i}}{{\boldsymbol{q}}_t} + \frac{1}{2}{{\boldsymbol{q}}_{xx}} + s{\boldsymbol{q}}{{\boldsymbol{q}}^\dag }{\boldsymbol{q}} + {\gamma _4}({{\boldsymbol{q}}_{xxxx}} + 2s{\boldsymbol{qq}}_x^\dag {{\boldsymbol{q}}_x}\\
 &+ 2s{{\boldsymbol{q}}_x}{\boldsymbol{q}}_x^\dag {\boldsymbol{q}} + 6s{{\boldsymbol{q}}_x}{{\boldsymbol{q}}^\dag }{{\boldsymbol{q}}_x} + 4s{{\boldsymbol{q}}_{xx}}{{\boldsymbol{q}}^\dag }{\boldsymbol{q}} + 4s{\boldsymbol{q}}{{\boldsymbol{q}}^\dag }{{\boldsymbol{q}}_{xx}}\\
 &+ 2s{\boldsymbol{qq}}_{xx}^\dag {\boldsymbol{q}} + 6{\boldsymbol{q}}{({{\boldsymbol{q}}^\dag }{\boldsymbol{q}})^2}) = {\boldsymbol{0}},
\end{split}
\end{equation}
where ${\boldsymbol{q}} = {({q_1},{q_2})^T}$, ${q_j} = {q_j}(x,t)$,  $j=1,2$, $s =  \pm 1$ and higher-order coefficient ${\gamma _4} \in R $. The symbol $\dag $ presents Hermitian conjugation, $T$ denotes the transpose. The vLPD equation reduces to its scalar counterpart when either $q_1$ or $q_2$ vanishes. If $\gamma _4=0$, it further reduces to the well-known Manakov equation. The vLPD equation is a higher-order integrable equation constructed by introducing fourth-order dispersion and associated higher-order nonlinear terms into the classical Manakov system \cite{YangPLA-2026,ZhaoMulti-2024}. Its two components are coupled via nonlinear interactions and can support abundant localized-wave structures \cite{Du-2025}.

The remainder of this paper is organized as follows. In Sec.II, the analytical expression of the breather is explicitly derived via the Darboux transformation. Furthermore, we determine the existence conditions and corresponding parameter regions for the degenerate and nondegenerate ABs based on wave-mode analysis. In Sec.III, we derive the analytical physical spectra and investigate the spectral characteristics of the two breather branches, with particular emphasis on higher-order spectral control, critical slowing, and universal spectral collapse. Section IV summarizes the main results and concludes the paper.

\section{The analysis of degenerate structures for Akhmediev breathers}
In this section, we derive breather solutions for the focusing case of Eq.\eqref{VLPD} via the Lax pair and Darboux transformation. These solutions provide the basis for the subsequent analysis of degenerate and nondegenerate modes. Furthermore, by exploiting the relations among characteristic roots, we obtain an explicit expression connecting spectral parameters and characteristic roots, which enables us to analyze the degenerate structures.
\subsection*{A. Darboux transformation}
In what follows we focus on the focusing case $s=1$, for which ABs arise on a finite-amplitude plane-wave background
\begin{equation}
\begin{split}
&q_j^{[0]} = {a_j}{\rm e^{i{\theta _j}}},\quad {\theta _j} = {b_j}x + {h_j}t,\quad j = 1,2,\\
&{h_j} =  - \frac{1}{2}b_j^2 + A + {\gamma _4}\left( {b_j^4 - 4\tilde A - 4{b_j}\hat A - 4Ab_j^2 + 6{A^2}} \right),\\
&A = a_1^2 + a_2^2, \tilde A = a_1^2b_1^2 + a_2^2b_2^2, \hat A = a_1^2{b_1} + a_2^2{b_2}.
\end{split}
\label{back}\end{equation}
The integrable structure of Eq.\eqref{VLPD} allows the localized solutions to be generated analytically from the plane-wave seed. In particular, Eq.\eqref{VLPD} admits a $3\times3$ Lax representation \cite{YangPLA-2026}
\begin{equation*}
\begin{array}{l}
{\Phi _x} = U\Phi ,{\Phi _t} = V\Phi ,\\
U = {\rm{i}}\left( {\begin{array}{*{20}{c}}
\lambda &{q_1^ * }&{q_2^ * }\\
{{q_1}}&{ - \lambda }&0\\
{{q_2}}&0&{ - \lambda }
\end{array}} \right),
\end{array}
\end{equation*}
\begin{equation}\label{Lax}
\begin{aligned}
V &= {\rm{i}}(1 - 8\gamma _4 {\lambda ^2})({\lambda ^2}J + \lambda Q - \frac{J}{2}({\rm{i}}{Q_x} + {Q^2}))\\
\quad  &- 2{\rm{i}}\gamma _4 \lambda ({\rm{i}}{Q_x}Q - {\rm{i}}Q{Q_x} - 2{Q^3} - {Q_{xx}})\\
\quad  &- {\rm{i}}\gamma _4 J(Q{Q_{xx}} + {Q_{xx}}Q - Q_x^2 + 3{\rm{i}}{Q^2}{Q_x}\\
\quad  &+ 3{\rm{i}}{Q_x}{Q^2} + 3{Q^4} + {\rm{i}}{Q_{xxx}}),\\
J &= \left( {\begin{array}{*{20}{c}}
1&0&0\\
0&{ - 1}&0\\
0&0&{ - 1}
\end{array}} \right),\quad Q = \left( {\begin{array}{*{20}{c}}
0&{q_1^ * }&{q_2^ * }\\
{{q_1}}&0&0\\
{{q_2}}&0&0
\end{array}} \right),
\end{aligned}
\end{equation}
where $\Phi$ stands for the complex matrix-valued wave function, while $\lambda$ represents the spectral parameter. The compatibility condition of the Lax pair,
${U_t} - {V_x} + \left[ {U,V} \right] = 0,\;\left[ {U,V} \right] = UV - VU$
is equivalent to Eq.\eqref{VLPD} for $s=1$, confirming its integrability. The Lax pair Eq.\eqref{Lax} associated with Eq.\eqref{VLPD} takes a special form, which ensures that the same spectral parameter $\lambda $ corresponds to two paired characteristic roots $\chi $ and ${\chi '=\chi+\omega+\rm i\alpha}$. Their relationship is as follows
\begin{equation}
\lambda  = \frac{1}{2}\left( {\chi  - \frac{{a_1^2}}{{\chi  + {b_1}}} - \frac{{a_2^2}}{{\chi  + {b_2}}}} \right).
\label{root-re}\end{equation}
Given the conditions $
\lambda(\chi)=\lambda(\chi')
$ and $
\chi'=\chi+\omega+{\rm i}\alpha
$, an important relationship
\begin{equation}
1 + \frac{{a_1^2}}{{\left( {\chi  + {b_1}} \right)\left( {\chi ' + {b_1}} \right)}} + \frac{{a_2^2}}{{\left( {\chi  + {b_2}} \right)\left( {\chi ' + {b_2}} \right)}} = 0
\end{equation}
is established. Furthermore, from the foregoing relations, we obtain four characteristic roots for $\chi$ under the symmetric background $a_1=a_2=a$, $b_1=-b_2=\beta$
\begin{equation}\begin{split}
{\chi _1} &=  - \frac{{\omega  + {\rm{i}}\alpha }}{2} - \sqrt {\mu  - \sqrt \nu  } ,\\
{\chi _2}& =  - \frac{{\omega  + {\rm{i}}\alpha }}{2} + \sqrt {\mu  - \sqrt \nu  } ,\\
{\chi _3} &=  - \frac{{\omega  + {\rm{i}}\alpha }}{2} - \sqrt {\mu  + \sqrt \nu  } ,\\
{\chi _4} &=  - \frac{{\omega  + {\rm{i}}\alpha }}{2} + \sqrt {\mu  + \sqrt \nu  } ,
\end{split}\end{equation}
with
\begin{equation}\begin{split}
&\mu= {\beta ^2} - {a^2} + \frac{{{{\left( {\omega  + {\rm{i}}\alpha } \right)}^2}}}{4},\\
&\nu= {a^4} - 4{a^2}{\beta ^2} + {\left( {\omega  + {\rm{i}}\alpha } \right)^2}{\beta ^2},\\
&\alpha, \omega  \in R,
\end{split}\end{equation}
Next, we construct breather solutions via the Darboux transformation
\begin{equation}
q_j^{[1]} = q_j^{[0]} + 2\left( {\lambda _1^ *  - {\lambda _1}} \right)\frac{{\varphi _{11}^ * {\varphi _{1,j + 1}}}}{{{{\left| {{\varphi _{11}}} \right|}^2} + {{\left| {{\varphi _{12}}} \right|}^2} + {{\left| {{\varphi _{13}}} \right|}^2}}},j = 1,2,
\label{huxi}\end{equation}
where
\begin{equation}
\begin{split}
{\varphi _{11}} &= {l_1}{{\rm{e}}^{{\rm{i}}{\Omega ^{\left( 1 \right)}}}} + {l_2}{{\rm{e}}^{{\rm{i}}{\Omega ^{\left( 2 \right)}}}} + {l_3}{{\rm{e}}^{{\rm{i}}{\Omega ^{\left( 3 \right)}}}},\\
{\varphi _{12}} &= q_1^{[0]}\left( {{l_1}\frac{{{{\rm{e}}^{{\rm{i}}{\Omega ^{\left( 1 \right)}}}}}}{{{\chi ^{\left( 1 \right)}} + \beta }} + {l_2}\frac{{{{\rm{e}}^{{\rm{i}}{\Omega ^{\left( 2 \right)}}}}}}{{{\chi ^{\left( 2 \right)}} + \beta }} + {l_3}\frac{{{{\rm{e}}^{{\rm{i}}{\Omega ^{\left( 3 \right)}}}}}}{{{\chi ^{\left( 3 \right)}} + \beta }}} \right),\\
{\varphi _{13}} &= q_2^{[0]}\left( {{l_1}\frac{{{{\rm{e}}^{{\rm{i}}{\Omega ^{\left( 1 \right)}}}}}}{{{\chi ^{\left( 1 \right)}} - \beta }} + {l_2}\frac{{{{\rm{e}}^{{\rm{i}}{\Omega ^{\left( 2 \right)}}}}}}{{{\chi ^{\left( 2 \right)}} - \beta }} + {l_3}\frac{{{{\rm{e}}^{{\rm{i}}{\Omega ^{\left( 3 \right)}}}}}}{{{\chi ^{\left( 3 \right)}} - \beta }}} \right),\\
{\Omega ^{\left( m \right)}} &= \left( {{\chi ^{\left( m \right)}} - {\lambda _1}} \right)x + \left( {\frac{{{\chi ^{\left( m \right)2}}}}{2} - {\lambda _1 ^2} - A} \right.\\
&\left. { - {\gamma _4}\left( {{\chi ^{\left( m \right)4}} - 4A{\chi ^{\left( m \right)2}} - 4\tilde A + 6{A^2} - 8{\lambda _1 ^4}} \right)} \right)t,\\
m&=1,2,3.
\end{split}
\end{equation}
Here, with ${\chi ^{\left( 1 \right)}} = {\chi _k}\left( {k = 1,2,3,4} \right)$, ${\chi ^{\left( 2 \right)}} = {\chi '_k} = {\chi _k} + \omega  + {\rm{i}}\alpha ,$ ${\chi ^{\left( 3 \right)}} = 2{\lambda _1} - {b_1} - {b_2} - {\chi _k} - {\chi '_k}$ and ${l_1} = {l_2} = 1,$ ${l_3} = 0$, the exact analytical expression of the breather solutions is derived, providing a basis for the subsequent analysis of degenerate structures.
\subsection*{B. Analysis of degenerate structures}
\begin{figure*}[!htbp]
\captionsetup[subfloat]{labelfont=bf,font=normalsize}
\centering
\subfloat[] {\includegraphics[width=3.8cm,height=3.0cm,angle=0]{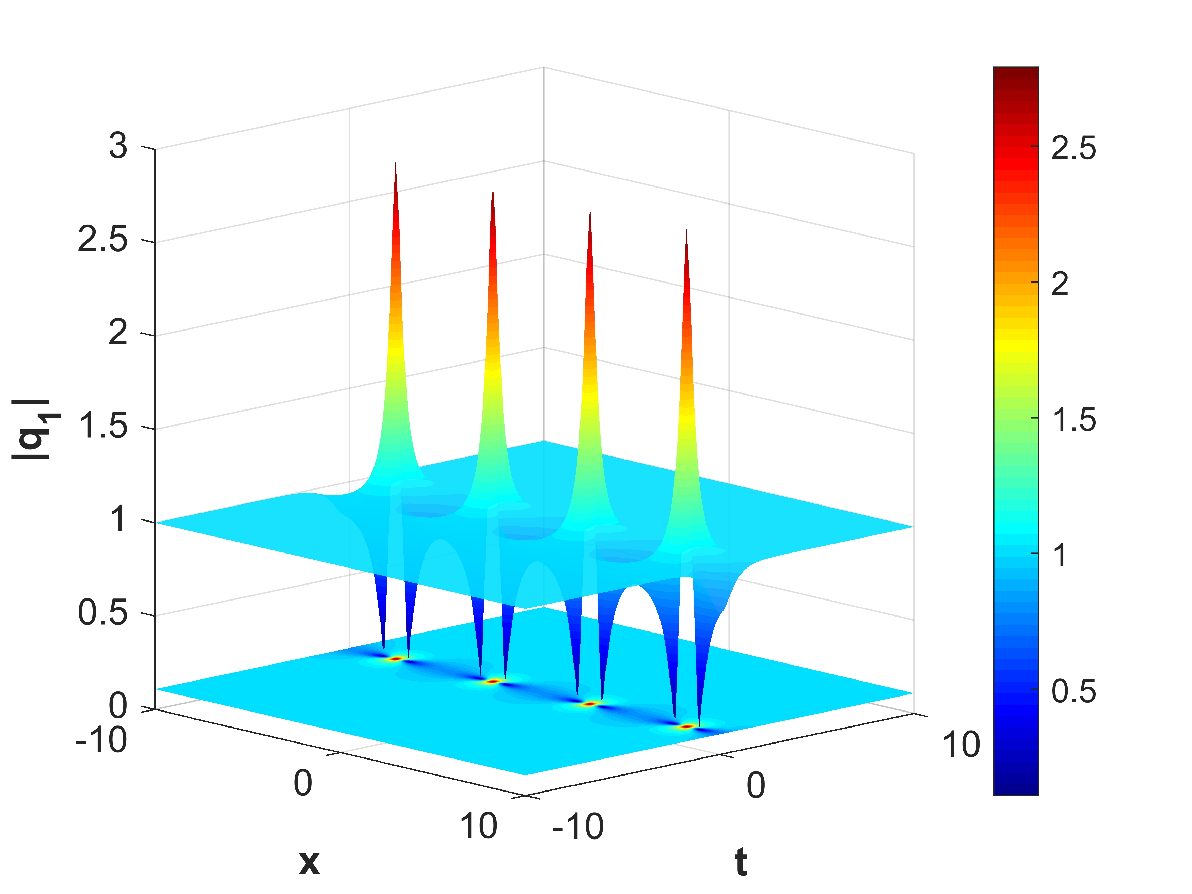}}~
\subfloat[] {\includegraphics[width=3.8cm,height=3.0cm,angle=0]{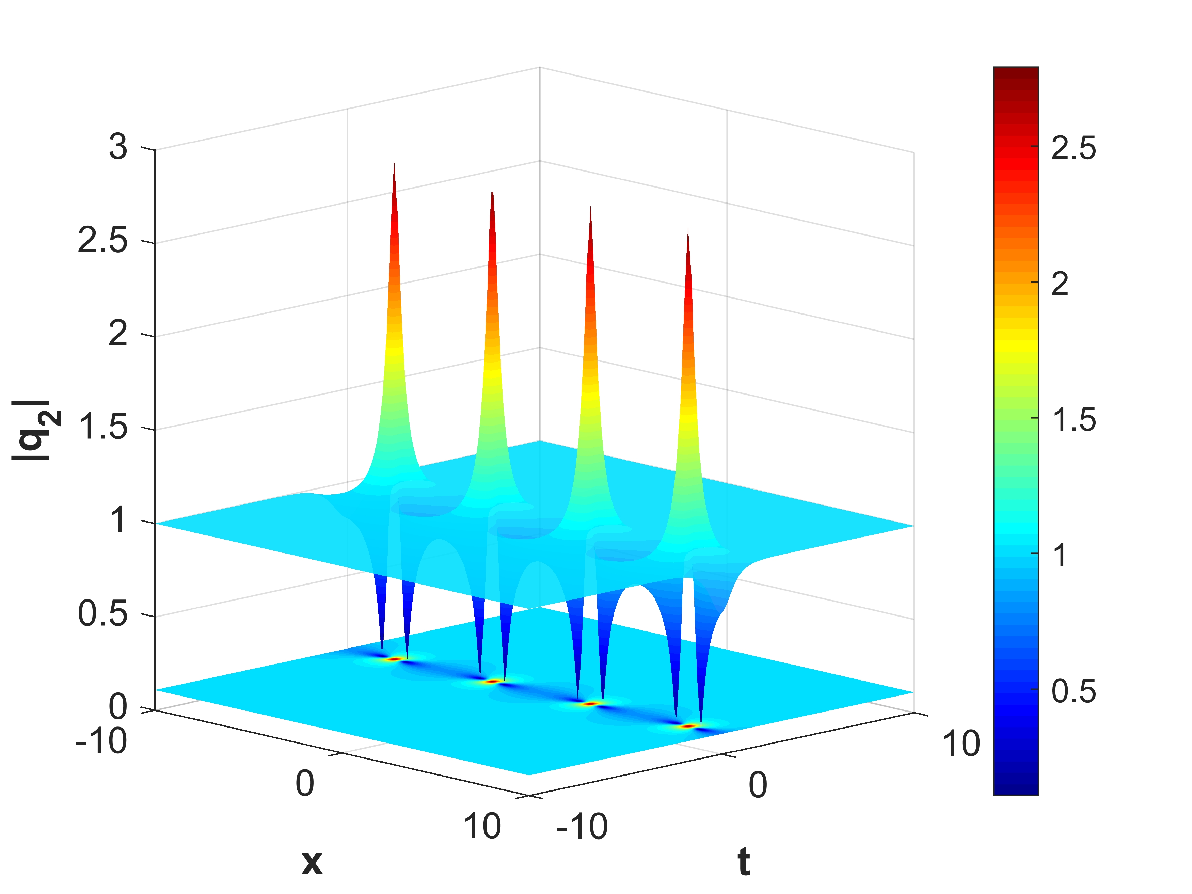}}~
\subfloat[] {\includegraphics[width=3.8cm,height=3.0cm,angle=0]{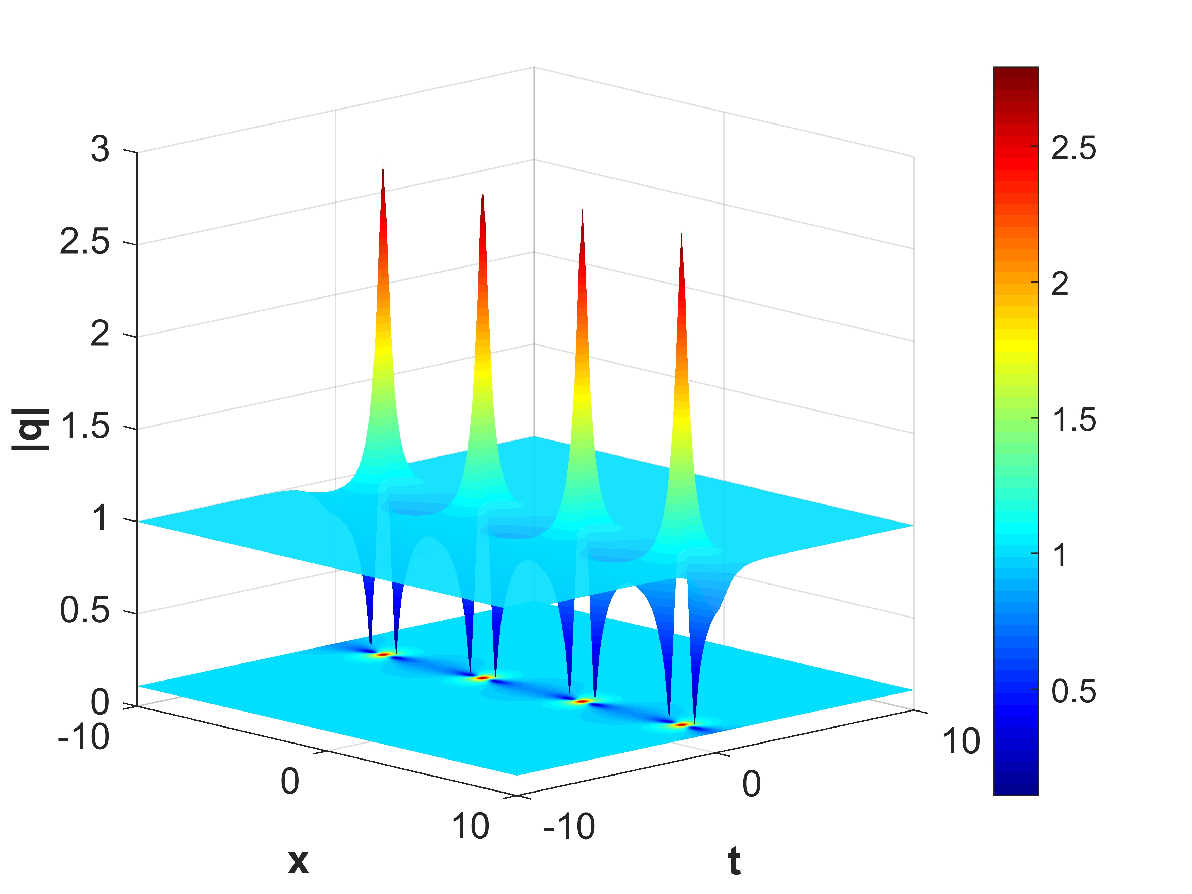}}~\\
\subfloat[] {\includegraphics[width=3.8cm,height=3.0cm,angle=0]{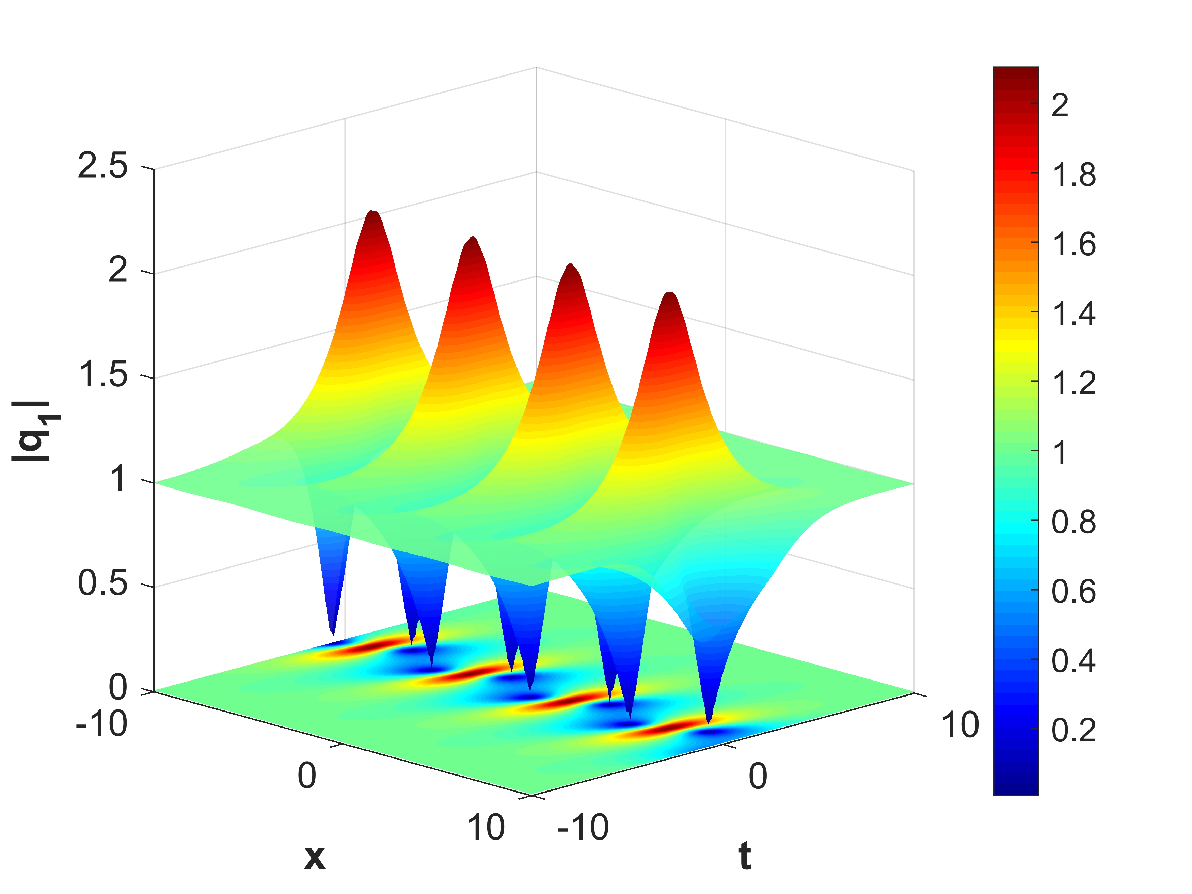}}~
\subfloat[] {\includegraphics[width=3.8cm,height=3.0cm,angle=0]{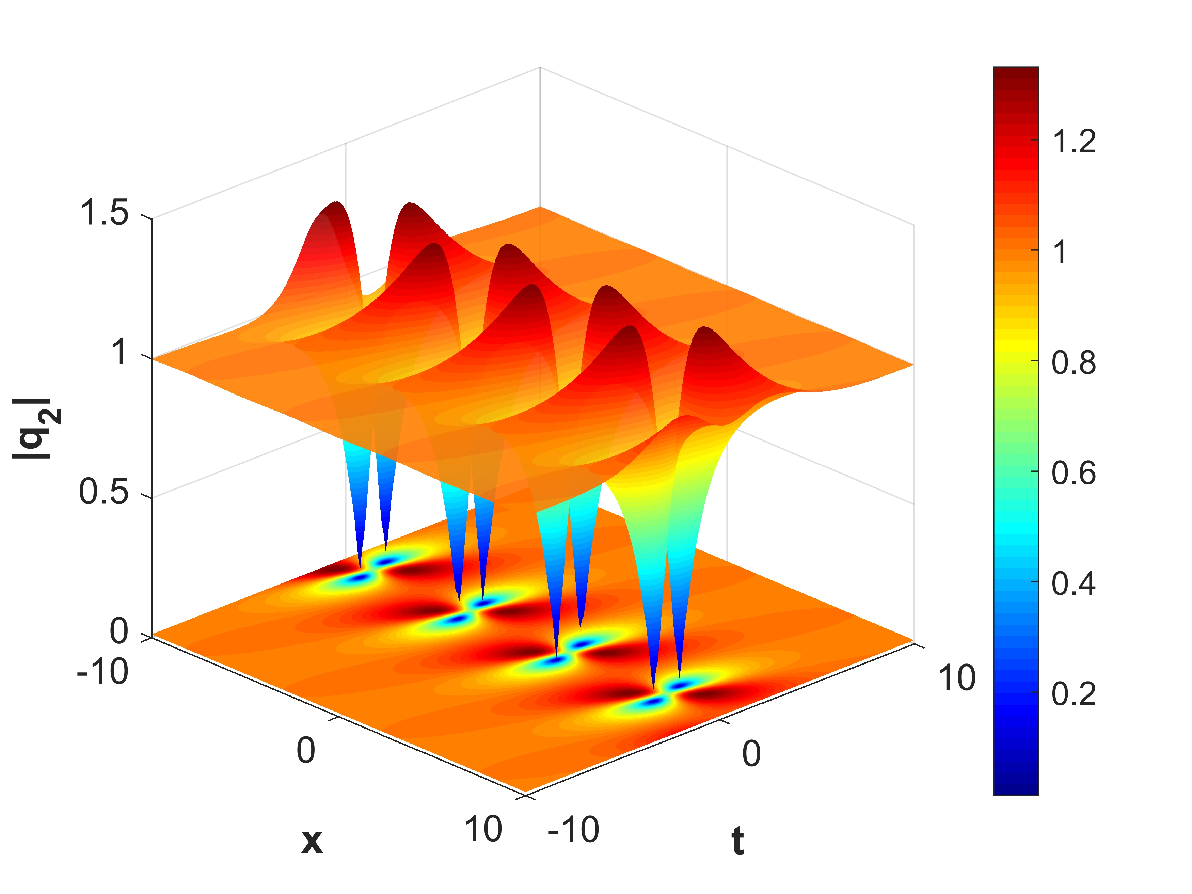}}~
\subfloat[] {\includegraphics[width=3.8cm,height=3.0cm,angle=0]{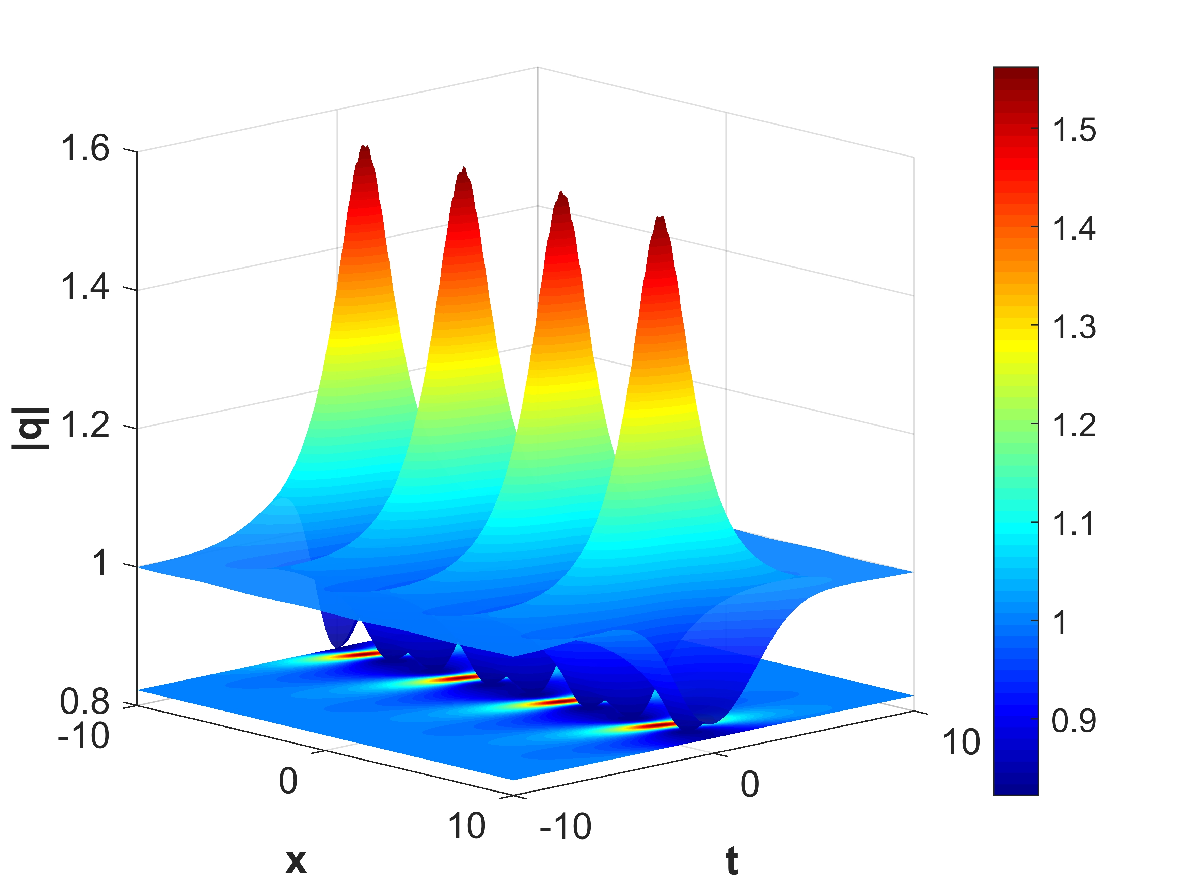}}~\\
\begin{minipage}{\textwidth}
\setlength{\parindent}{0pt} 
\setlength{\parskip}{8pt}   
\justifying                
\small \textbf{Figure 1.} (Color online) Two-component amplitude patterns of vector ABs $|q_{j}(x,t)|$ for different relative background wavenumbers, leading to qualitatively distinct wave structures. The composite amplitude reads $|q(x,t)| = \sqrt {\frac{{|{q_1}{|^2} + |{q_2}{|^2}}}{2}} $: (a)-(c) degenerate scenario with $\beta=0.1$, (d)-(f) nondegenerate scenario with $\beta=0.65$. The other parameters take $a=1$, $\omega=1.2$, ${\gamma _4}=0.1$.
\end{minipage}
\end{figure*}

The distinction between degenerate and nondegenerate localized waves constitutes a fundamental feature of multicomponent nonlinear systems. Unlike scalar breathers, vector breathers generally involve multiple spectral modes, whose relative relations govern whether the two field components exhibit correlated or independent dynamical behaviors. Accordingly, identifying degenerate structures is vital for classifying exact solutions. It also helps us understand the symmetry of component profiles, the energy distribution between the two wave fields, and the associated physical spectra discussed in the next section. Earlier classifications of vector localized waves were mainly based on the eigenvalue structure or, equivalently, on a critical relative background wavenumber. For a symmetric two-component background $a_1=a_2=a$ and $b_1=-b_2=\beta$, the parameter space can be divided by a critical value ${\beta _c} = \sqrt {\frac{{{a^4}}}{{4{a^2} - {\omega ^2} + {\alpha ^2} + \frac{{4{\alpha ^2}{\omega ^2}}}{{4{a^2} - {\omega ^2} + {\alpha ^2}}}}}} $ \cite{LiuPD-2022}. Solutions satisfying
$\beta^2\leq \beta_c^2$ belong to the degenerate regime, whereas $\beta^2>\beta_c^2$ corresponds to the nondegenerate regime. Such a criterion provides a convenient global classification in parameter space, but by itself it does not directly reveal how the internal wave modes combine to produce the different vector structures. The wave-mode criterion is consistent with the classification based on the critical relative wavenumber, but it provides additional physical information. In this work, we focus on vector ABs, which are characterized by temporal localization and pronounced spatial periodicity. Accordingly, we set $\alpha  = 0$, $\omega  \ne 0$ for the breather solution Eq.\eqref{huxi}. To further analyze the degenerate structures of vector ABs, we recast their analytical expression derived from the Darboux transformation as follows
\begin{equation}
q_j^{[1]} = {\rho _j}q_j^{[0]}\frac{{\cosh (\Gamma  + {\rm{i}}{\delta _j}) + \varpi \cos (\Lambda  + {\rm{i}}{\gamma _j})}}{{\cosh \Gamma  + \varpi \cos \Lambda }},\quad j = 1,2.
\label{DB-huxi}\end{equation}
where $q_j^{[0]}$ stand for the plane-wave background Eq.\eqref{back} and
\begin{equation}
\begin{split}
{\rho _j} &=\frac{{\left( {{\chi ^ * } + {b_j}} \right)\left( {{{\chi '}^ * } + {b_j}} \right)}}{{\left| {\chi  + {b_j}} \right|\left| {\chi ' + {b_j}} \right|}} ,\\
\varpi  &= \left| {\frac{{2{\chi _i}}}{{2{\chi _i} +  {\rm{i}}\omega }}} \right|,\\
{\delta _j} &= \arg  \left[ {{{\left( {{\chi ^ * } + {b_j}} \right)\left( {\chi ' + {b_j}} \right)}}} \right],\\
{\gamma _j} &=  - \ln \frac{{\left| {\chi  + {b_j}} \right|}}{{\left| {\chi ' + {b_j}} \right|}}.
\end{split}\label{rho}
\end{equation}
Furthermore, $\Gamma $ and $\Lambda $ in Eq.\eqref{DB-huxi} characterize the localization and periodicity, respectively. Their explicit expressions read
\begin{equation}
\begin{split}
\Gamma  &=  { \omega {\rm Z}} t,\\
\Lambda  &= \omega x +  {\omega \Re } t + \arg \frac{{2{\chi _i}}}{{2{\chi _i} - {\rm{i}}\omega }},
\end{split}
\label{Gamma}
\end{equation}
with
\begin{equation}
\begin{split}
\Re  &= {\rm{X}} - {\gamma _4}\left[ {4\left( {{{\rm{X}}^3} - 3{\rm{X}}{{\rm{Y}}^2}} \right) + {\rm{X}} {{\omega ^2} } } { - 16{a^2}{\rm{X}}} \right],\\
{\rm Z} &= {\rm{Y}} - {\gamma _4}\left[ {4\left( {{\rm{3}}{{\rm{X}}^2}{\rm{Y}} - {{\rm{Y}}^3}} \right) + {\rm{Y}} {{\omega ^2} } } {  - 16{a^2}{\rm{Y}}} \right],\\
{\rm{X}} &= {\chi _r} + \frac{\omega }{2},{\rm{Y}} = {\chi _i}.
\end{split}
\end{equation}
Without loss of generality, the subscripts $r$ and $i$ denote the real and imaginary parts of the complex parameter $\chi$, respectively. We now focus on the role of the relative wave number in triggering degenerate behavior. When $b_1=b_2$, the associated eigenfunctions become proportional, which corresponds to the scalar reduction of the vector system. Therefore, we have been discussing symmetrical backgrounds $a_1=a_2=a$ and $b_1=-b_2=\beta$ subsequently. In addition, the spectral equation can admit multiple characteristic roots, and different characteristic roots give rise to distinct breather spectra and dynamical features.

To analyze the structures of degenerate and nondegenerate vector ABs, we employ a new modal analysis approach that departs from earlier wave-number classification methods. The vector nature of Eq.\eqref{DB-huxi} allows the fundamental breather to contain two distinct wave modes associated with the paired characteristic roots $\chi$ and $\chi'=\chi+\omega$. The physical properties of the vector ABs are determined not only by the existence of these two modes but also by their relation to the two background components. Consequently, the vector ABs can be separated into degenerate and nondegenerate families. For the symmetric background, the four spectral roots satisfy pairwise symmetry relations. In particular,
\begin{equation}
\begin{split}
&\chi'_1+\chi_2=0,\\
&\chi'_3+\chi_4=0.
\end{split}
\end{equation}
These relations connect an eigenmode in one spectral branch with a symmetry-related mode in the other branch. Together with the exchange symmetry between the two wave components, they provide a natural mode-based interpretation of degeneracy. In other words, each component of the vector ABs contains modes associated with two characteristic roots $\chi$ and $\chi'$. Since each characteristic root is complex, we investigate the degenerate structures by analyzing the four quantities ${\chi _r}$, ${\chi _i}$, ${\chi '_r}$, ${\chi '_i}$. Furthermore, it is evident that each modal component consists of both a solitary part and a periodic part, with their explicit expressions given below
\begin{equation}
\begin{split}
{\phi _P}(\chi ) &= \exp \left\{ {{\rm{i}}{\chi _r}x + {\rm{i}}P({\chi _r},{\chi _i})t} \right\},\\
{\phi _L}(\chi ) &= \exp \left\{ { - {\chi _i}x - L({\chi _r},{\chi _i})t} \right\},\\
P({\chi _r},{\chi _i}) &= \frac{1}{2}\left( {\chi _r^2 - \chi _i^2} \right) - {\gamma _4}\left[ {\chi _r^4 - 6\chi _r^2\chi _i^2} \right.\\
&\left. { + \chi _i^4 - 8{a^2}\left( {\chi _r^2 - \chi _i^2} \right)} \right],\\
L({\chi _r},{\chi _i}) &= {\chi _r}{\chi _i}\left[ {1 - 4{\gamma _4}\left( {\chi _r^2 - \chi _i^2 - 4{a^2}} \right)} \right].
\end{split}
\end{equation}
Therefore, if the periodic and solitary parts of the two modes corresponding to $\chi$ and $\chi'$ are identical, the vector ABs are degenerate. It is nondegenerate otherwise, with the two modes showing different periodic and localized behaviors.

Consequently, our calculations confirm that the condition ${\chi _r} + {\chi '_r} = 0$ corresponds to degenerate breathers, in agreement with the classification via the critical wave-number criterion. To illustrate the structural differences between the two regimes, representative degenerate and nondegenerate vector ABs are shown in Fig.1. Specifically speaking, Fig.1(a)-(c) and (d)-(f) display typical degenerate and nondegenerate vector ABs, respectively. In the degenerate regime, the vector ABs exhibit a uniform periodic scale and its localized structures obey symmetry relations. The two components share similar fundamental profiles, both taking the form of bright breathers. For the nondegenerate vector ABs, the condition $\chi_r+\chi_r'\neq0$ breaks this mode symmetry. The two constituent modes then possess different periodic and localized characteristics, and their nonlinear superposition produces two dynamically distinct vector components. Compared with the degenerate case, the two components generally exhibit different modulation depths, localization widths, and spatial oscillation patterns. This asymmetry reflects the independent contribution of the two spectral modes and provides a direct signature of the nondegenerate structure. Furthermore, Fig.2 illustrates the existence regions of the degenerate and nondegenerate vector ABs on the $(\omega,\beta)$ plane for the two spectral branches. The black solid curves are determined by the critical relative-wavenumber condition and therefore separate the degenerate region (DR) from the nondegenerate region (NDR). For the $\chi_{1,2}$ branch shown in Fig.2(a), the region enclosed by the black curves corresponds to degenerate vector ABs, whereas the regions outside the critical boundary correspond to nondegenerate vector ABs. For the $\chi_{3,4}$ branch in Fig.2(b), the admissible nondegenerate solutions are distributed in two symmetric regions with respect to $\beta=0$, reflecting the different spectral structure of this branch. The red solid curves denote the state-transition condition induced by the fourth-order effect. It is worth noting that these transition curves lie entirely within the nondegenerate regions. This implies that the state transition is a further dynamical constraint imposed on the nondegenerate vector ABs rather than a boundary separating degenerate and nondegenerate states. This distinction suggests that degeneracy and state transition originate from different mechanisms, which can be further resolved through the physical spectra of the corresponding vector ABs.

\begin{figure}[!htbp]
\captionsetup[subfloat]{labelfont=bf,font=normalsize}
\centering

\subfloat[]{\includegraphics[width=0.48\columnwidth]{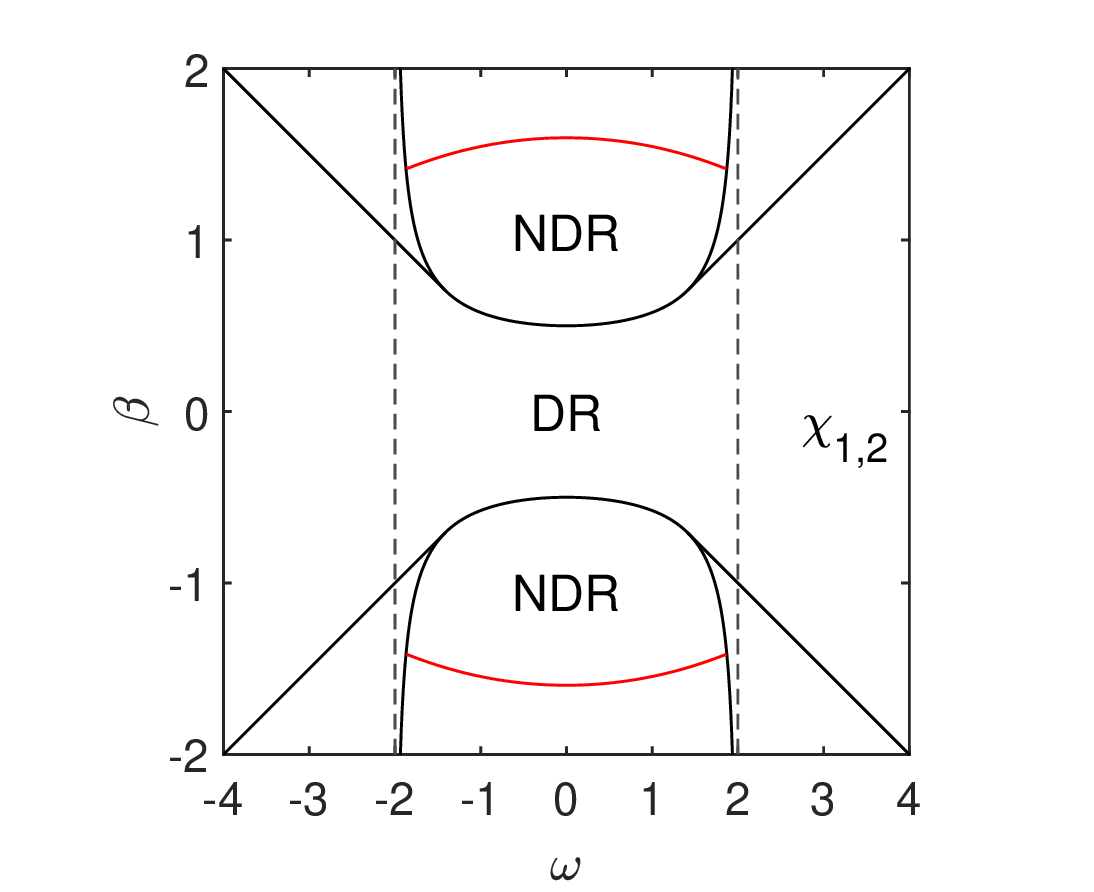}}~
\subfloat[]{\includegraphics[width=0.48\columnwidth]{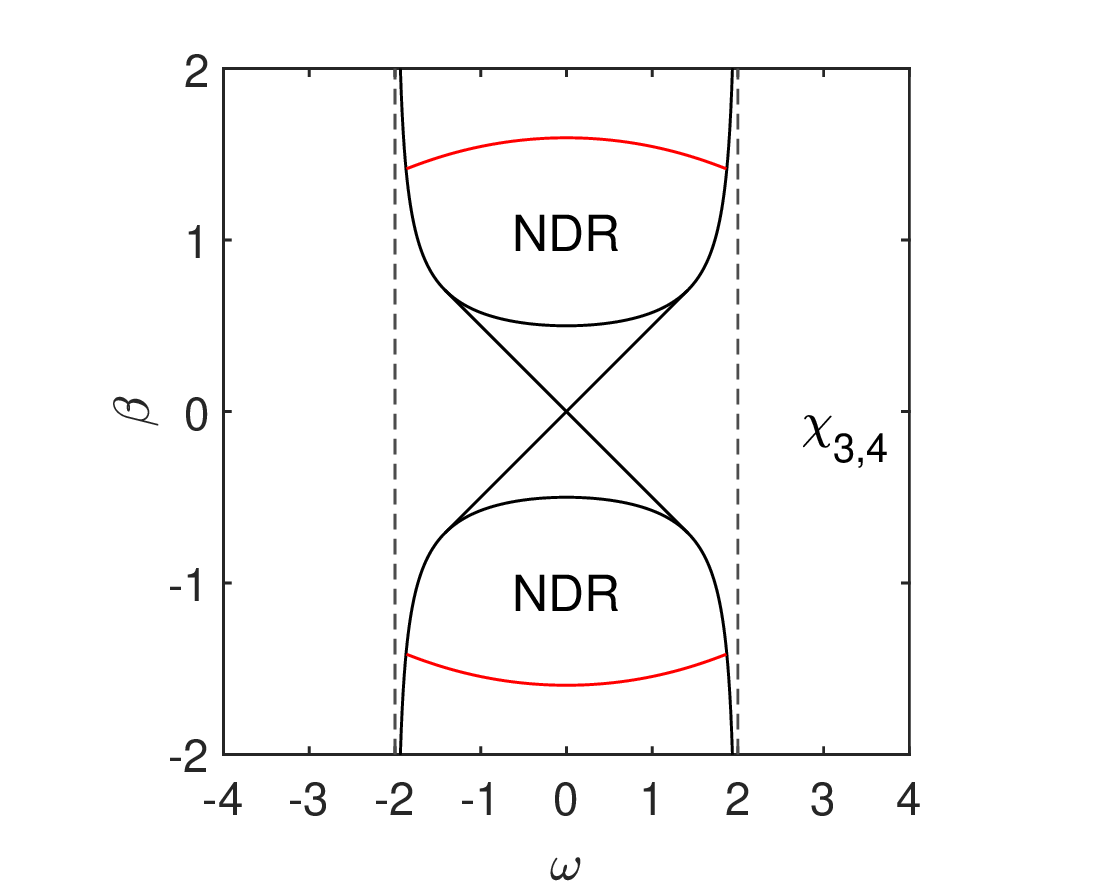}}

\begin{minipage}{\columnwidth}
\setlength{\parindent}{0pt}
\setlength{\parskip}{0pt}
\justifying
\small
\textbf{Figure 2.} (Color online) The existence diagrams of degenerate and
nondegenerate vector ABs when $a=1$ and ${\gamma _4}=0.1$. The short forms `NDR' and `DR' represent `nondegenerate region' and `degenerate region', respectively. (a) The branch associated with $\chi_{1,2}$. (b) The branch associated with $\chi_{3,4}$. The black curves separate degenerate and nondegenerate breathers, while the red curves denote the conditions for state transitions within nondegenerate vector breathers.
\end{minipage}
\end{figure}

\section{The spectral analysis for vector Akhmediev breathers}
The degenerate and nondegenerate structures discussed above characterize how the two constituent wave modes are organized in the vector ABs. However, the spatiotemporal profiles alone do not directly reveal how these modes redistribute their energy among the carrier and sidebands, nor how the fourth-order effect modifies such redistribution during the breather evolution. To resolve these dynamical features, we now investigate the physical spectra of the vector ABs analytically. Taking advantage of their spatial periodicity, the exact vector ABs are decomposed into discrete Fourier modes, which allows the amplitudes of the carrier and individual sidebands to be obtained in closed form.

The spectral analysis is developed along three closely connected directions. We first establish the characteristic spectral distributions of degenerate and nondegenerate vector ABs and identify the symmetry breaking between their two vector components. Then, we examine how the fourth-order coefficient $\gamma_4$ controls the temporal evolution of individual spectral modes. Although $\gamma_4$ does not alter the degenerate-nondegenerate boundary determined by the spatial spectral problem, it enters the localized variable through the effective rate ${\rm Z}(\gamma_4)$, thereby providing a direct control of the spectral-evolution time scale. More importantly, when ${\rm Z}$ approaches zero at a critical fourth-order parameter, the characteristic spectral evolution becomes strongly slowed down, leading to a divergent peak time. This behavior motivates the introduction of the rescaled time
\begin{equation}
\tau=|\omega{\rm Z}|t,
\end{equation}
under which spectral evolutions obtained for different values of $\gamma_4$ collapse onto common curves. These results reveal that the fourth-order contribution acts not simply as a perturbation of the spectral profile, but as an effective temporal rescaling mechanism governing the entire sideband dynamics of the vector ABs.
\subsection*{A. Analytical physical spectra of degenerate and nondegenerate vector ABs}
For vector ABs solutions Eq.\eqref{DB-huxi}, due to their spatial periodicity, the physical spectra consist of discrete harmonics spaced by the fundamental modulation frequency $\omega$. Accordingly, Fourier-series expansion offers a natural route to analytically resolve the carrier and individual sideband components. The discrete physical spectra of the two-component vector ABs are presented
\begin{equation}
\begin{split}
&q_j^{[1]}= {\rho _j}q_j^{[0]}{F_j}(x,t),\quad j = 1, 2,\\
&{F_j}(x,t)= \frac{{\cosh (\Gamma  + {\rm{i}}{\delta _j}) + \varpi \cos (\Lambda  + {\rm{i}}{\gamma _j})}}{{\cosh \Gamma  + \varpi \cos \Lambda }},\\
&{F_j}(x,t)= \sum\limits_{n =  - \infty }^{ + \infty } {A_n^{(j)}} (t){{\rm{e}}^{{\rm{i}}n\Lambda }}.
\end{split}
\end{equation}
The Fourier coefficients ${A_n^{(j)}}$ evolve with $t$. Furthermore, the explicit expressions of the Fourier coefficients can be obtained using the residue theorem and contour integration
\begin{equation}
\begin{split}
&A_n^{(j)}= {B_j}{c_n} + \frac{\varpi }{2}{{\rm{e}}^{ - {\gamma _j}}}{c_{n - 1}} + \frac{\varpi }{2}{{\rm{e}}^{{\gamma _j}}}{c_{n + 1}},\\
&{B_j} = \cosh (\Gamma  + {\rm{i}}{\delta _j}),\quad j=1,2,\\
&{c_n}= \frac{{{r^{\left| n \right|}}}}{{\sqrt {{\rm{cos}}{{\rm{h}}^2}\Gamma  - {\varpi ^2}} }},
\end{split}
\label{ABpu}\end{equation}
where $r$ denotes the root inside the unit circle, with its expression given by $r = \frac{{ - {\rm{cosh}}\Gamma {\rm{ + }}\sqrt {{\rm{cos}}{{\rm{h}}^2}\Gamma  - {\varpi ^2}} }}{\varpi }$. It should be noted that Eq.\eqref{ABpu} describes the spectral evolution of the vector ABs. A detailed derivation of the analytical Fourier coefficients is given in the Appendix. The combined spectral mode $|A_n|$ associated with the two coupled wave fields is defined as
\begin{equation}
|A_n| = \sqrt {{{{| {A_n^{\left( 1 \right)}} |}^2} + {{| {A_n^{\left( 2 \right)}} |}^2}}}.
\label{compu}\end{equation}

\begin{figure}[!htbp]
\captionsetup[subfloat]{labelfont=bf,font=normalsize}
\centering

\subfloat[]{\includegraphics[width=0.48\columnwidth]{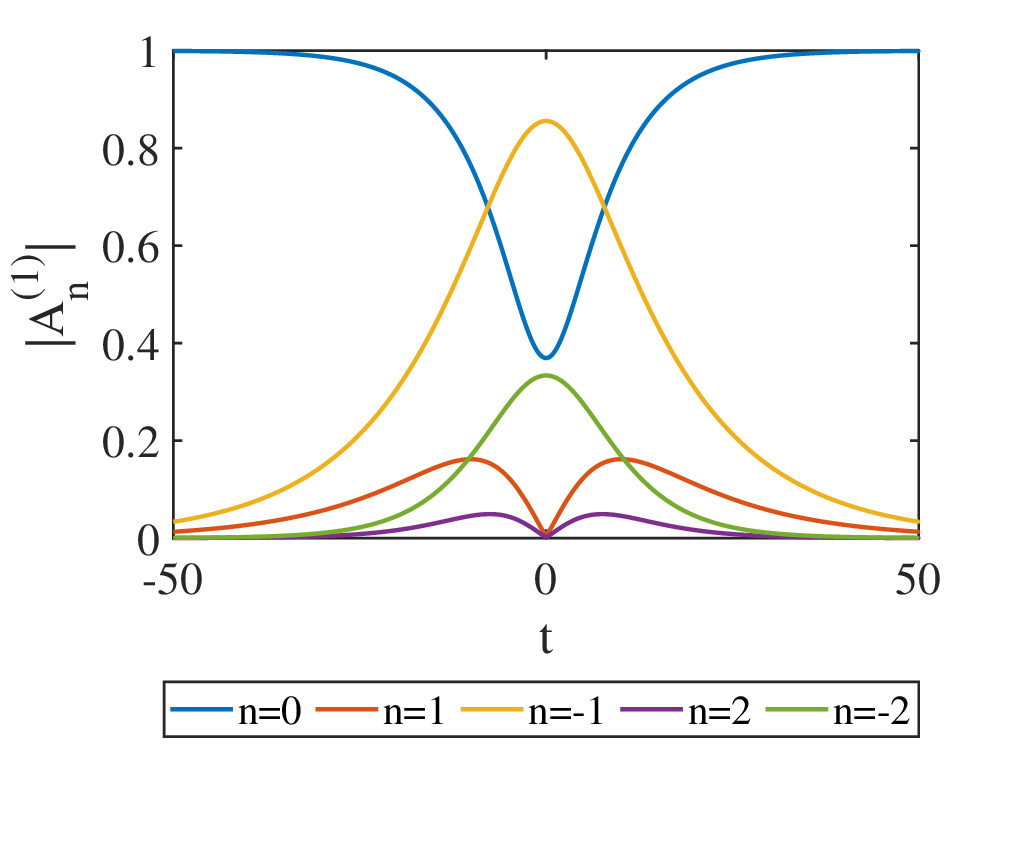}}~
\subfloat[]{\includegraphics[width=0.48\columnwidth]{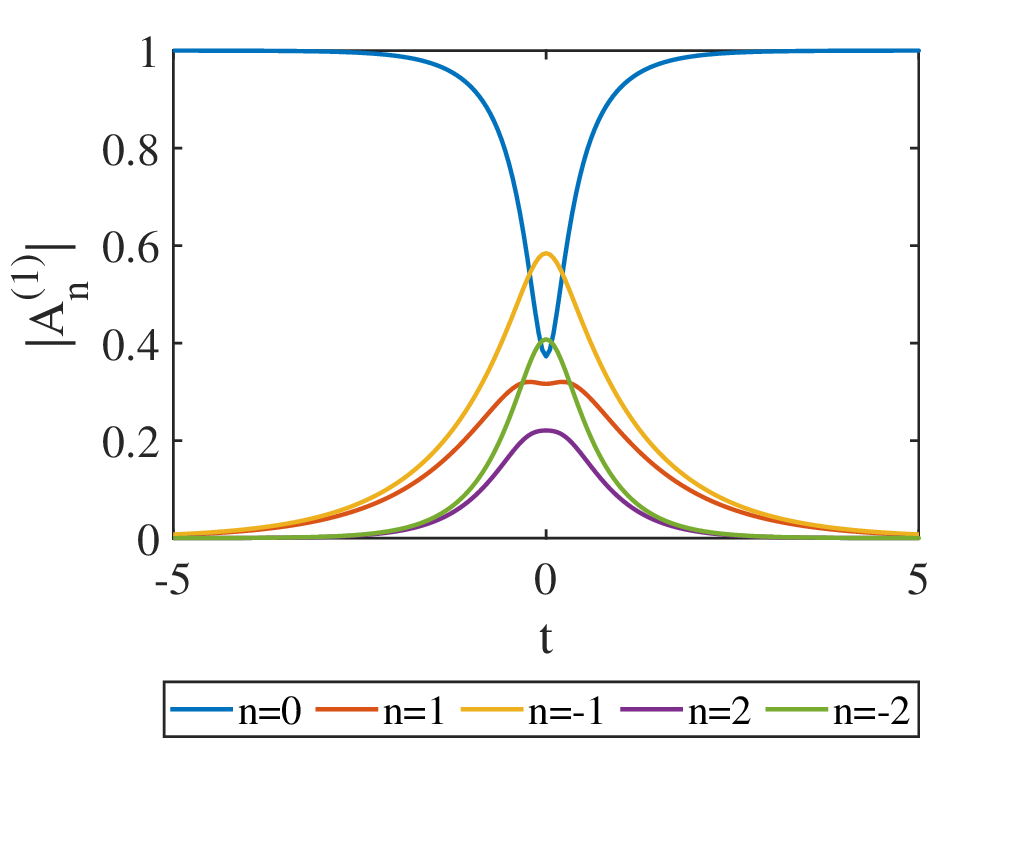}}~\\
\subfloat[]{\includegraphics[width=0.48\columnwidth]{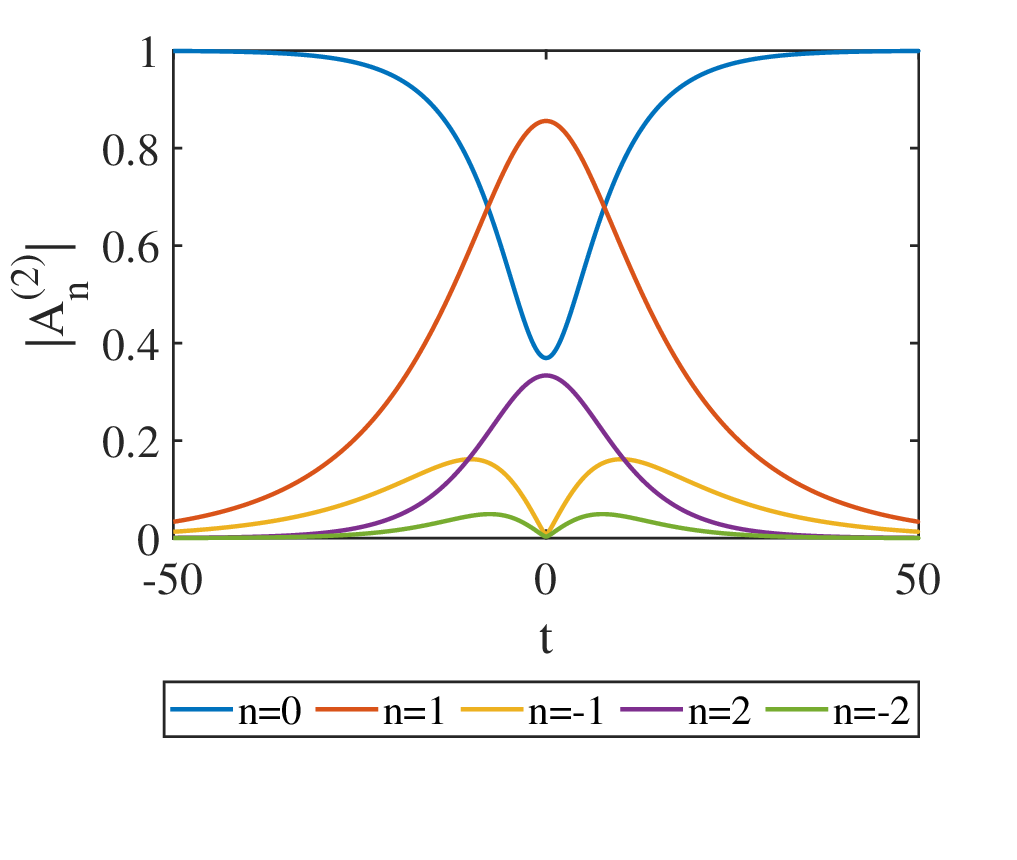}}~
\subfloat[]{\includegraphics[width=0.48\columnwidth]{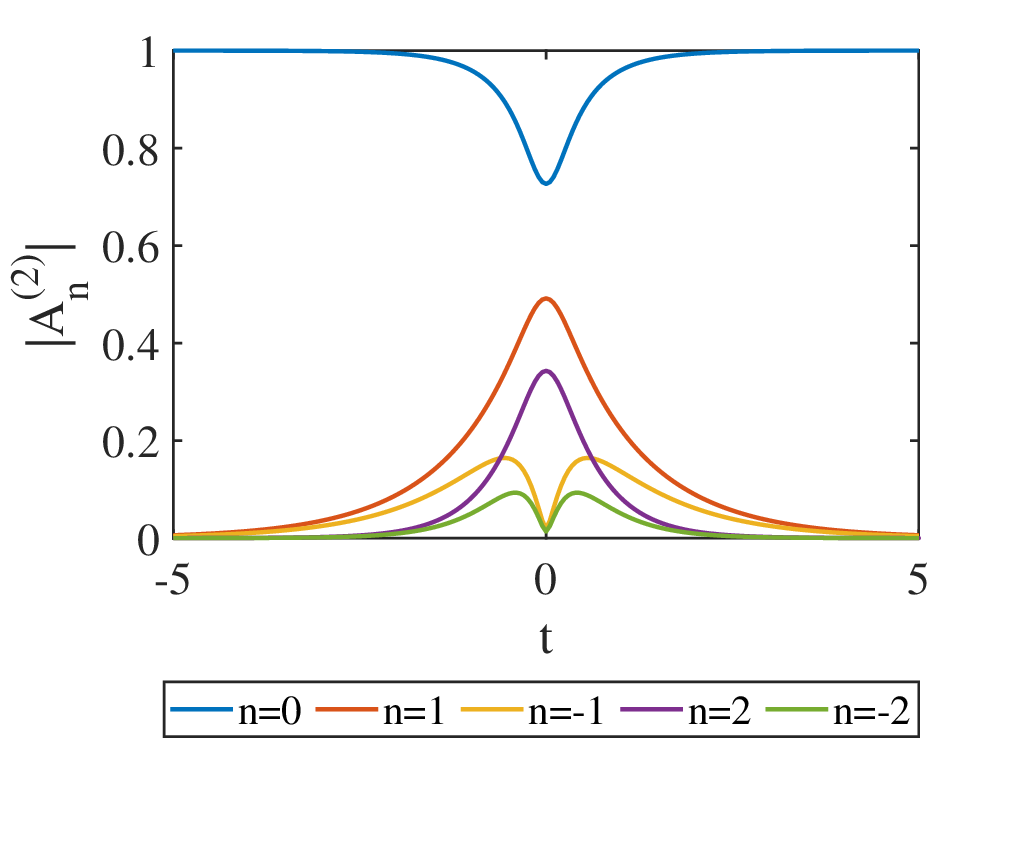}}~\\
\subfloat[]{\includegraphics[width=0.48\columnwidth]{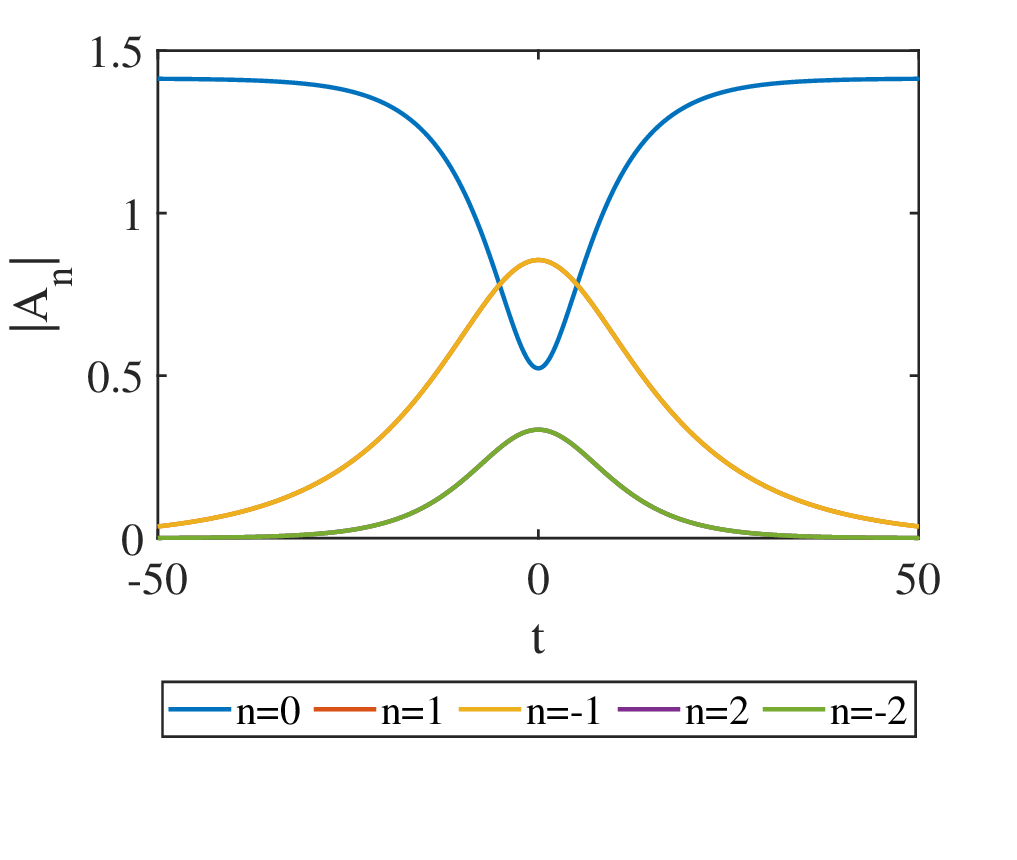}}~
\subfloat[]{\includegraphics[width=0.48\columnwidth]{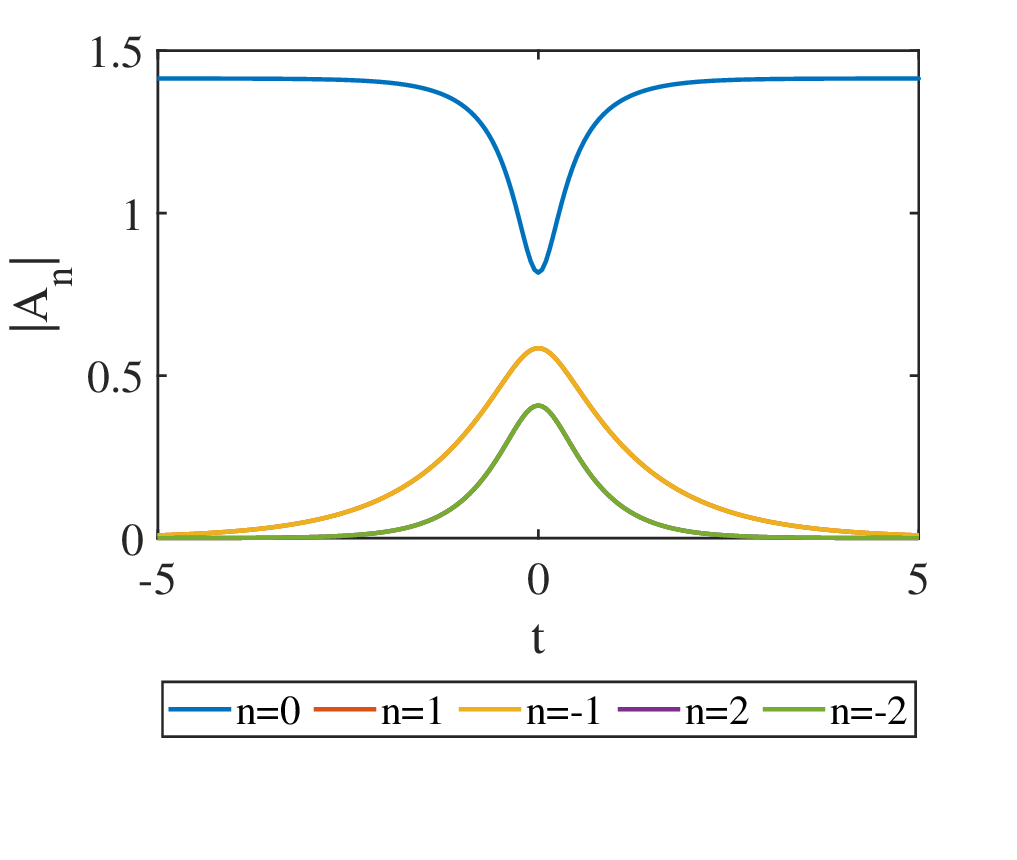}}~\\
\begin{minipage}{\columnwidth}
\setlength{\parindent}{0pt}
\setlength{\parskip}{0pt}
\justifying
\small
\textbf{Figure 3.} (Color online)  Discrete physical spectra of degenerate and nondegenerate vector ABs. (a),(c),(e) Spectral amplitudes of the two components and their combination for the degenerate vector ABs with $\beta=0.2$ and $\omega=0.3$; (b),(d),(f) spectral amplitudes of the two components and their combination for the nondegenerate vector ABs with $\beta=0.6$ and $\omega=0.6$. The other parameters are $a=1$ and $\gamma_4=0.05$.
\end{minipage}
\vspace{-3mm}
\end{figure}

To reveal the spectral signatures associated with the degenerate and nondegenerate structures, we next examine the evolution of the discrete Fourier modes obtained from Eqs.\eqref{ABpu} and \eqref{compu}. Fig.3 shows the physical spectra of the two vector components and the corresponding combined spectrum for representative degenerate and nondegenerate vector ABs. The discrete index $n=0$ denotes the carrier mode, while $n=\pm1$, $\pm2$, $\ldots$ represent the successive sidebands generated by the modulation. A distinct component-sideband symmetry is observed in the degenerate case, which can be showed in Figs.3(a) and (c). In fact, the component-sideband mirror symmetry can be established directly from the analytical Fourier
coefficients. In the degenerate regime, the condition $\chi_r+\chi'_r=0$, together with the symmetric background $b_1=-b_2=\beta$, yields
\begin{equation}
\begin{split}
\chi+b_1&=-(\chi'^*+b_2),\\
\chi'+b_1&=-(\chi^*+b_2).
\end{split}
\end{equation}
According to Eq.\eqref{rho}, these relations imply $\delta_1=\delta_2$ and $\gamma_1=-\gamma_2$, and hence $B_1=B_2$.
Substituting these relations into Eq.\eqref{ABpu}
and using $c_n=c_{-n}$, we obtain the exact spectral symmetry
\begin{figure*}[!htbp]
\captionsetup[subfloat]{labelfont=bf,font=normalsize}
\centering
\subfloat[] {\includegraphics[width=0.48\columnwidth]{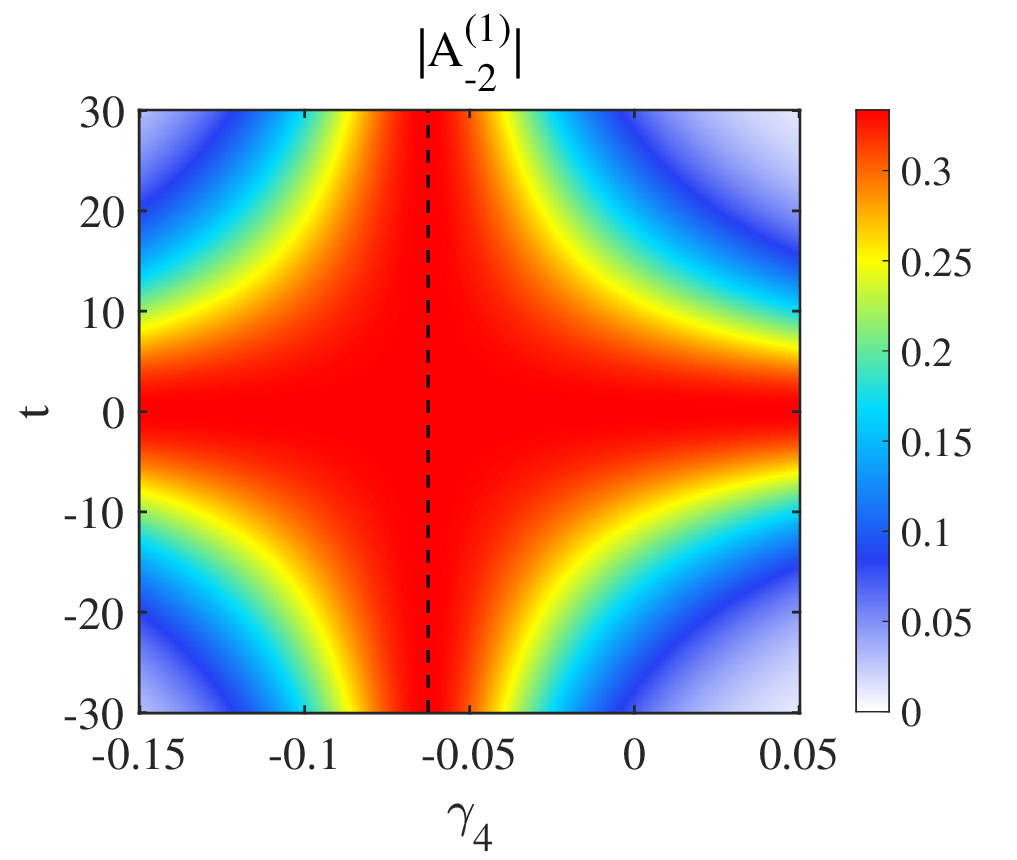}}~
\subfloat[] {\includegraphics[width=0.48\columnwidth]{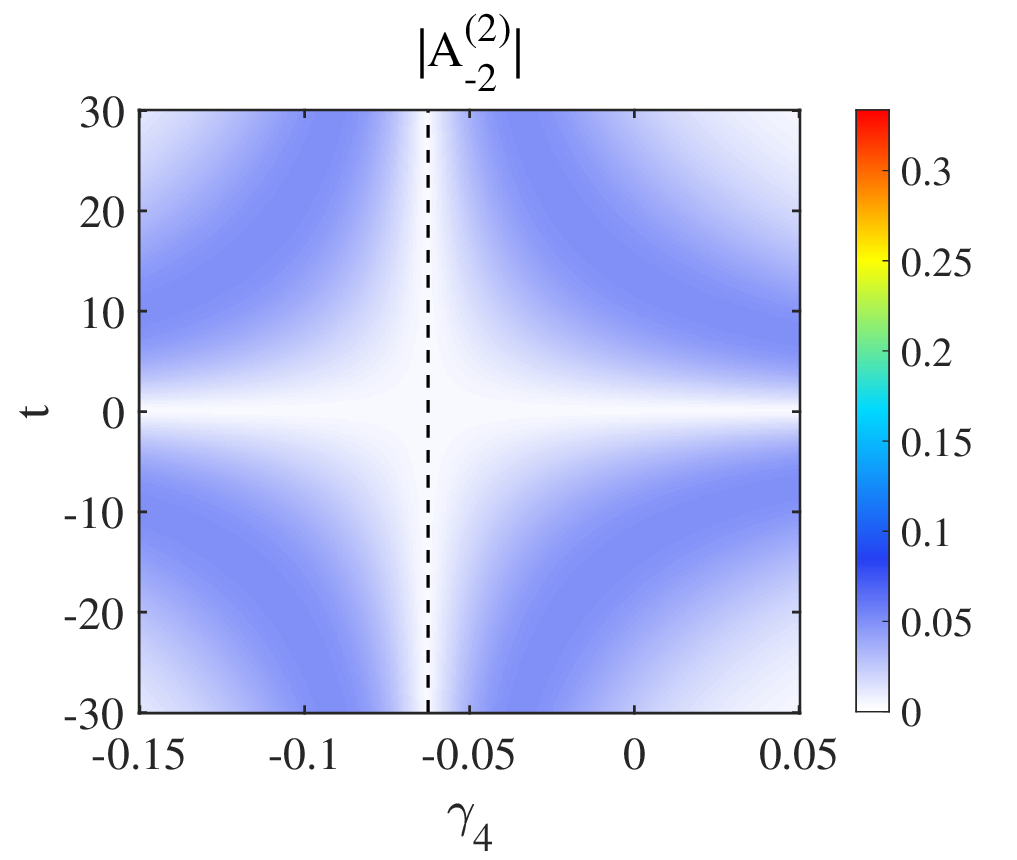}}~
\subfloat[] {\includegraphics[width=0.48\columnwidth]{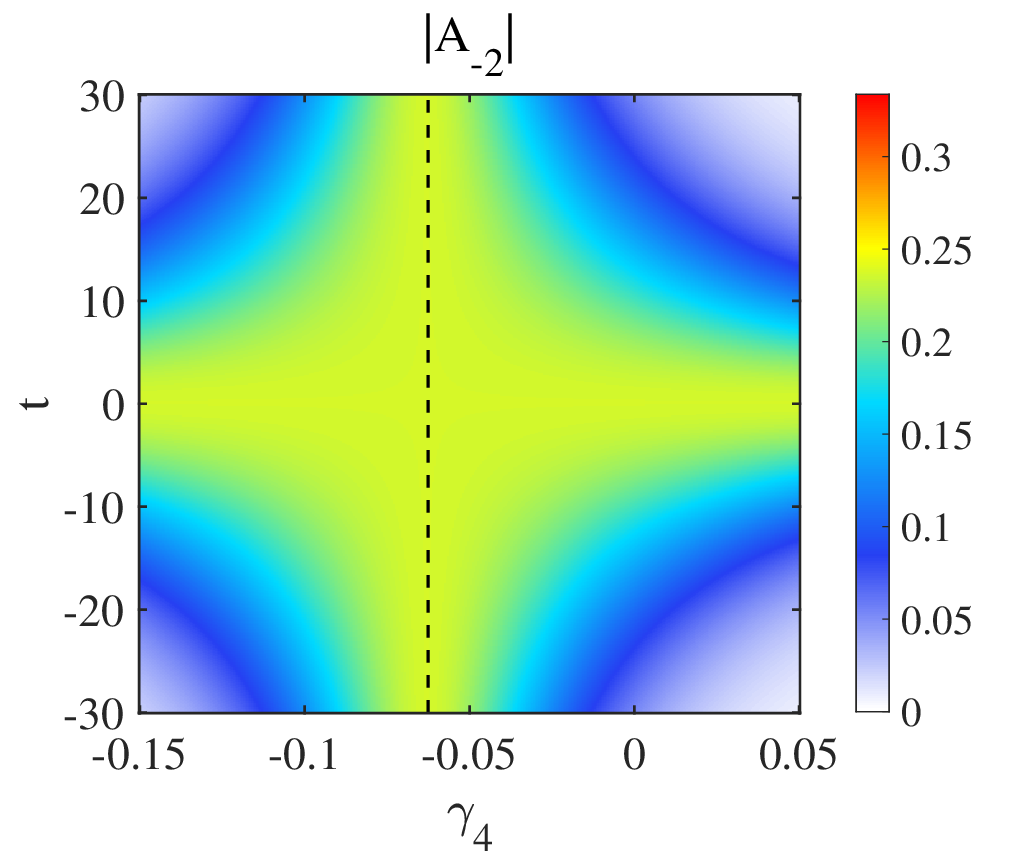}}~\\
\subfloat[] {\includegraphics[width=0.48\columnwidth]{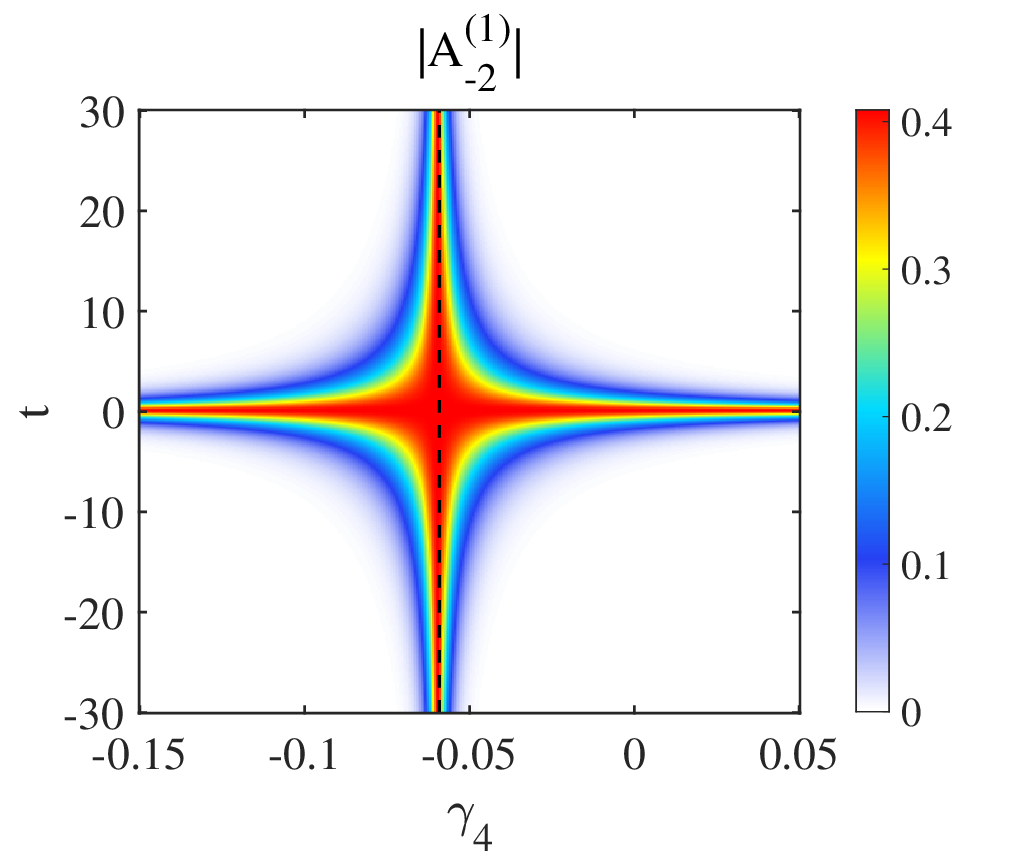}}~
\subfloat[] {\includegraphics[width=0.48\columnwidth]{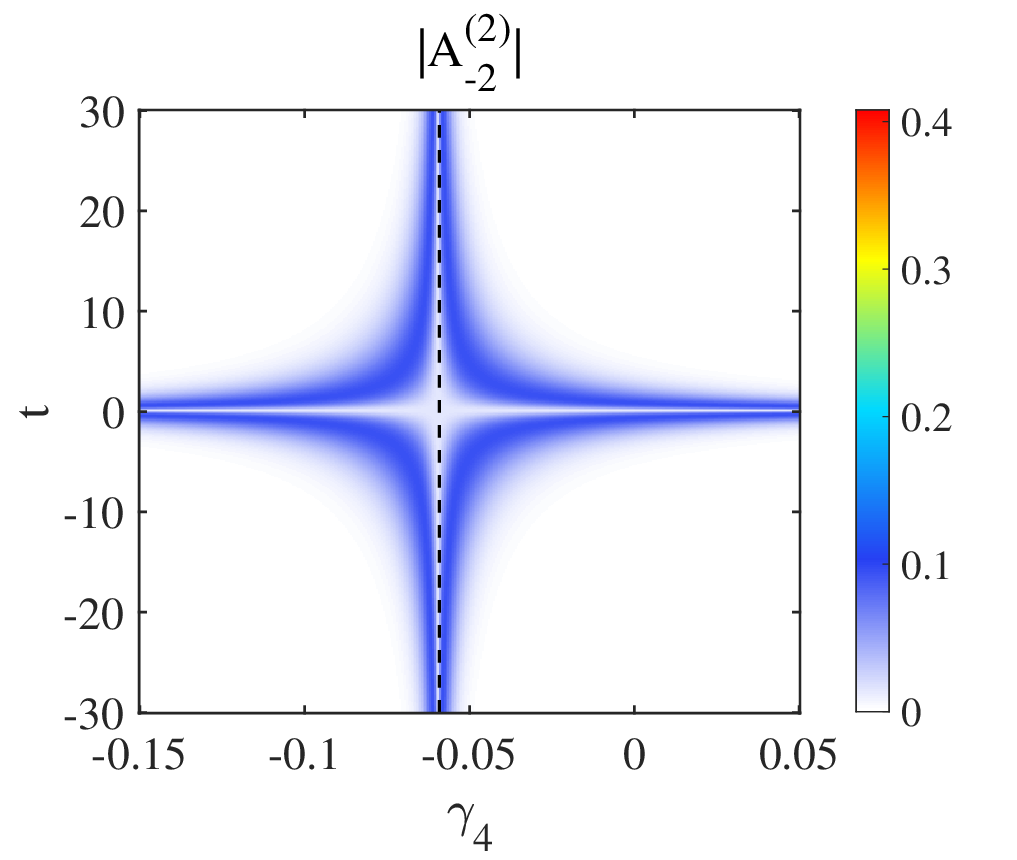}}~
\subfloat[] {\includegraphics[width=0.48\columnwidth]{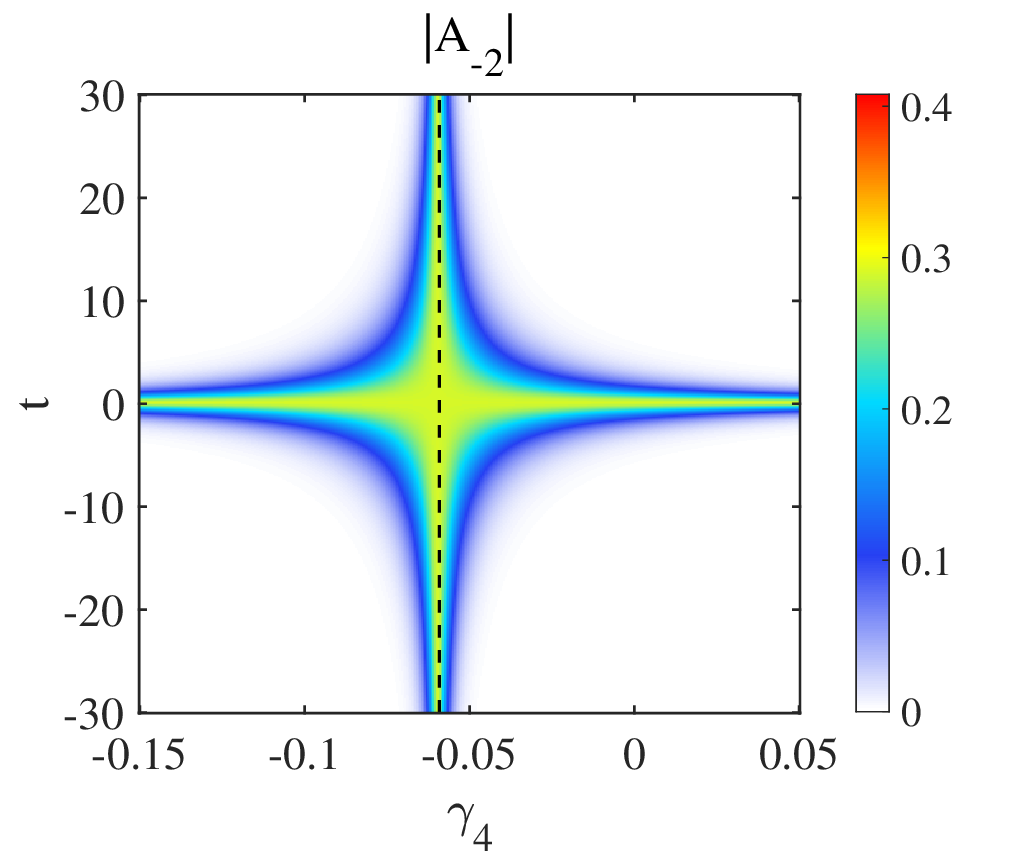}}~\\
\begin{minipage}{\textwidth}
\setlength{\parindent}{0pt} 
\setlength{\parskip}{8pt}   
\justifying                
\small \textbf{Figure 4.} (Color online) Dependence of the physical spectra on the fourth-order coefficient $\gamma_4$ and the evolution variable $t$. The upper and lower rows correspond to the degenerate and nondegenerate vector ABs, respectively. From left to right, the panels show the spectral amplitudes $|A_{-2}^{(1)}|$, $|A_{-2}^{(2)}|$, and the combined amplitude $|A_{-2}|$. The vertical dashed lines indicate the critical fourth-order coefficient $\gamma_{4s}$ determined by ${\rm Z}(\gamma_{4s})=0$. The parameters are the same as those used for the corresponding vector ABs in Fig.3.
\end{minipage}
\end{figure*}
\begin{equation}
|A_n^{(1)}(t)|=|A_{-n}^{(2)}(t)|,
\qquad n\in\mathbb{Z}.
\end{equation}
That is, the positive-$n$ sideband of one component is paired with the negative-$n$ sideband of the other component. Thus, although the spectrum of an individual component is generally asymmetric with respect to the carrier $n=0$, the two vector components together exhibit a global mirror correspondence under the simultaneous transformations
$q_1\leftrightarrow q_2$, $n\leftrightarrow -n$. This component-sideband symmetry constitutes a clear spectral signature of the degenerate vector ABs. The situation is qualitatively different for the nondegenerate vector ABs. Once the degeneracy condition is violated, the corresponding sideband amplitudes in the two components are no longer connected by the above mirror relation, and one generally has
\begin{equation}
|A_n^{(1)}(t)|\neq |A_{-n}^{(2)}(t)|.
\end{equation}
Consequently, the positive and negative sidebands acquire different spectral weights in the two components, leading to a pronounced intercomponent spectral asymmetry. This symmetry breaking is consistent with the distinct periodic and localized characteristics of the two constituent modes in the nondegenerate regime. Hence, the distinction between degenerate and nondegenerate vector ABs is encoded not only in their spatiotemporal structures, but also in the symmetry properties of their discrete physical spectra.

\subsection*{B. Higher-order spectral control and critical slowing}
Having established the intrinsic spectral signatures of degenerate and nondegenerate vector ABs, we next investigate how the fourth-order effect modifies their spectral evolution. The coefficient $\gamma_4$ does not alter the degenerate-nondegenerate classification determined by the spatial spectral problem. Instead, it appears explicitly in the temporal part of the breather solution and provides an effective control parameter for the evolution of discrete sidebands. One has
\begin{equation}
\begin{split}
\Gamma  &=  { \omega {\rm Z}} t,\\
{\rm Z} &= {\rm{Y}}\left[ {1 - {\gamma _4}\left( {4\left( {{\rm{3}}{{\rm{X}}^2} - {{\rm{Y}}^2}} \right) + {\omega ^2} - 16{a^2}} \right)} \right].
\end{split}\end{equation}
Based on this, it is obvious that the time dependence of the spectral amplitudes is introduced through $\Gamma$, and the fourth-order coefficient is mainly contained in the effective factor ${\rm Z}(\gamma_4)$. This higher-order control is illustrated in Fig.4. As $\gamma_4$ varies, the spectral patterns are continuously stretched or compressed along the temporal direction. In particular, the evolution becomes increasingly extended near the dashed critical line, indicating that the fourth-order term mainly modifies the characteristic spectral time scale rather than generating a new spectral state. Furthermore, we consider the case where
\begin{equation}
\Delta {A_{1}} = |{A_{1}}({\gamma _4},t)| - |{A_{1}}(0,t)|.
\end{equation}
\begin{figure}[!htbp]
\captionsetup[subfloat]{labelfont=bf,font=normalsize}
\centering

\subfloat[]{\includegraphics[width=0.48\columnwidth]{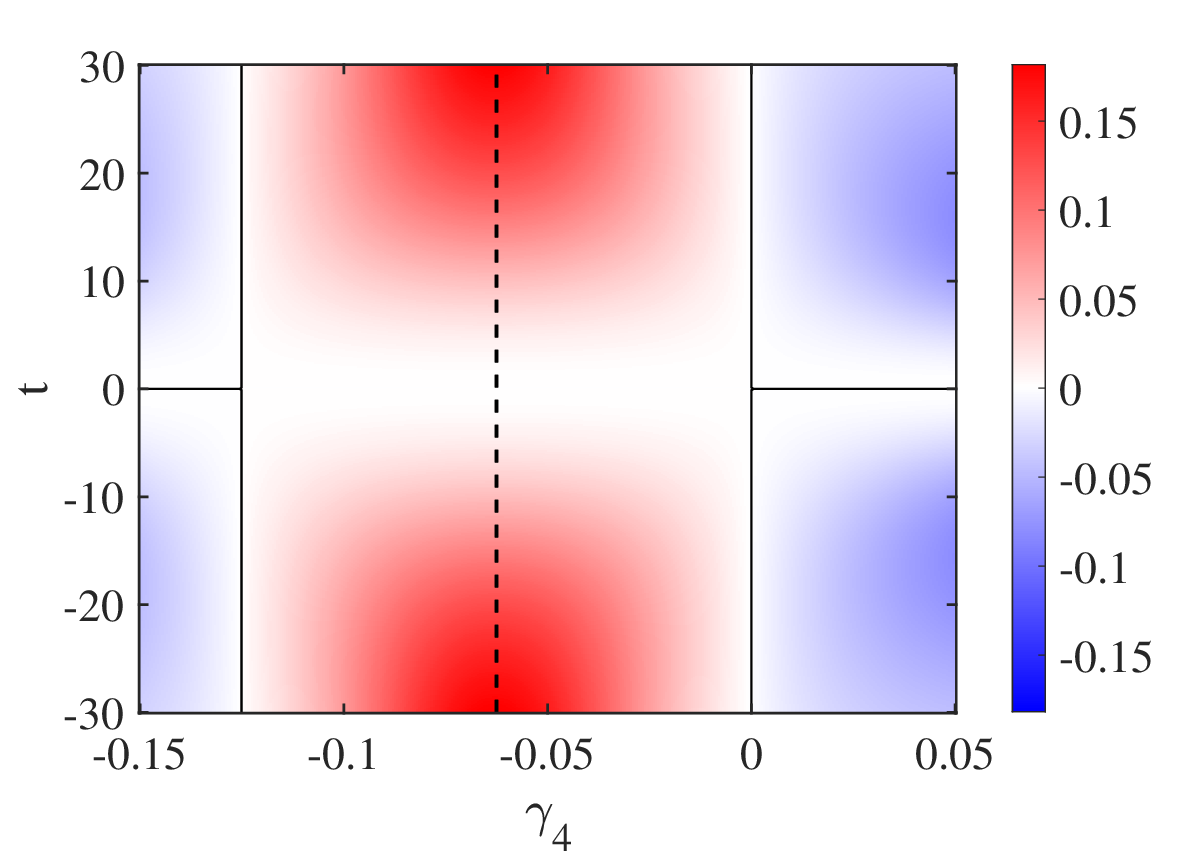}}~
\subfloat[]{\includegraphics[width=0.48\columnwidth]{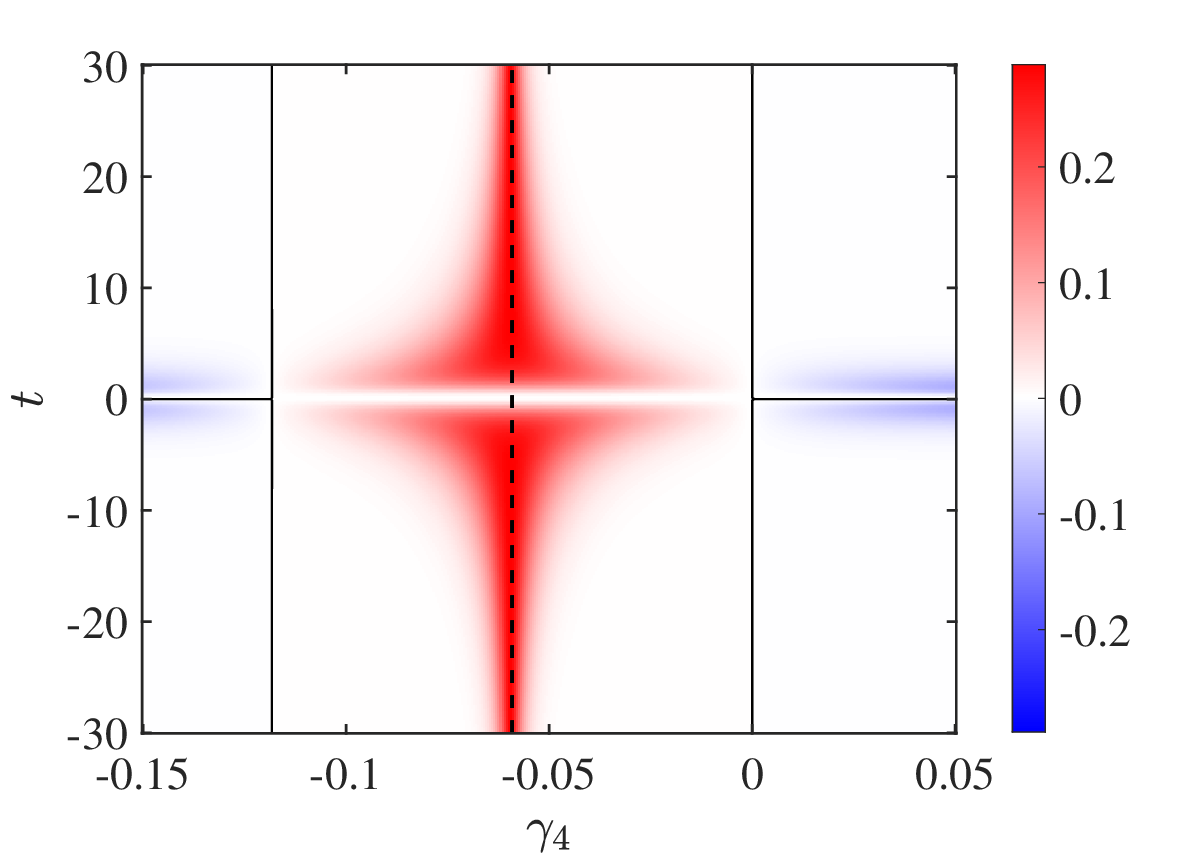}}~\\
\subfloat[]{\includegraphics[width=0.48\columnwidth]{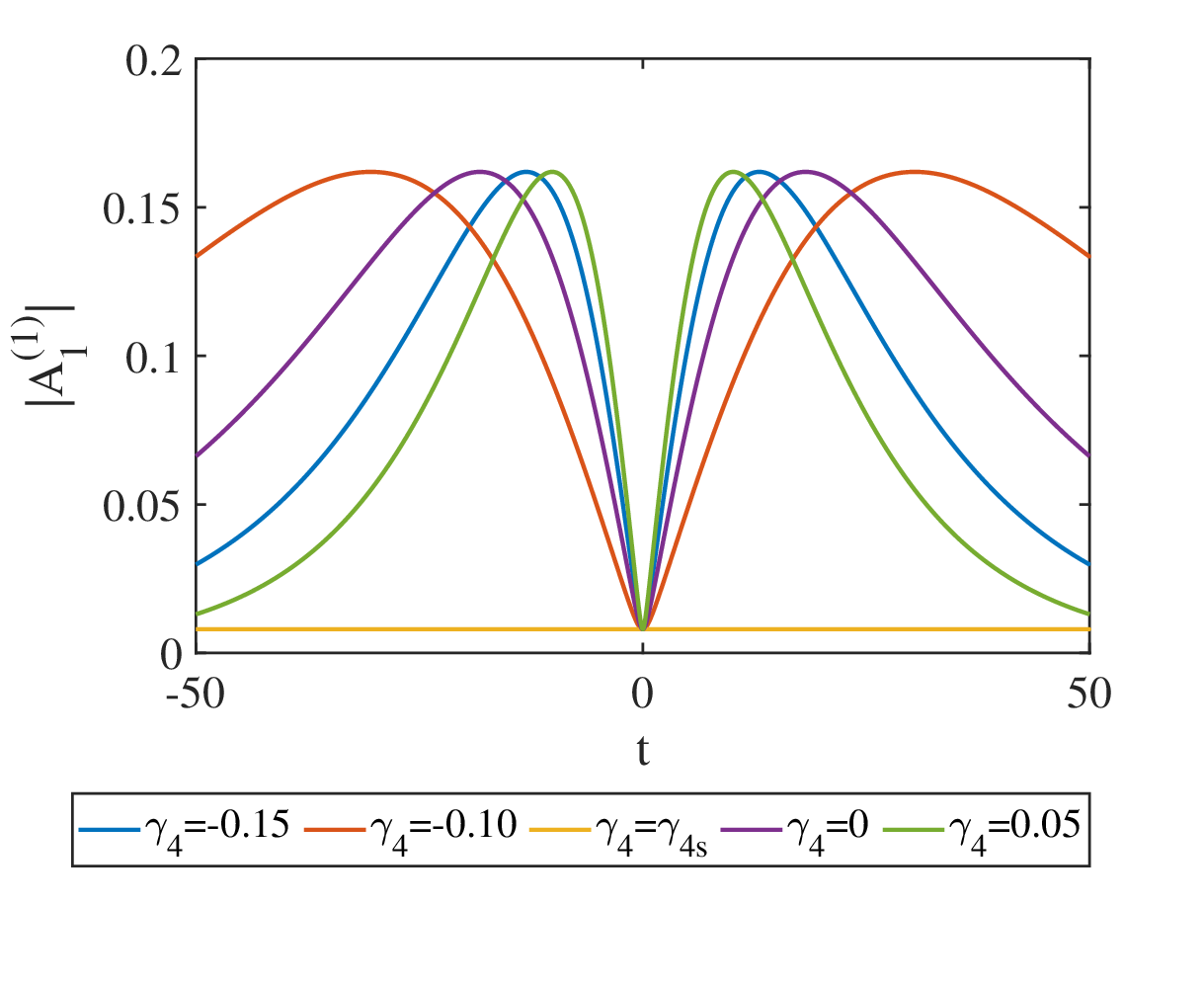}}~
\subfloat[]{\includegraphics[width=0.48\columnwidth]{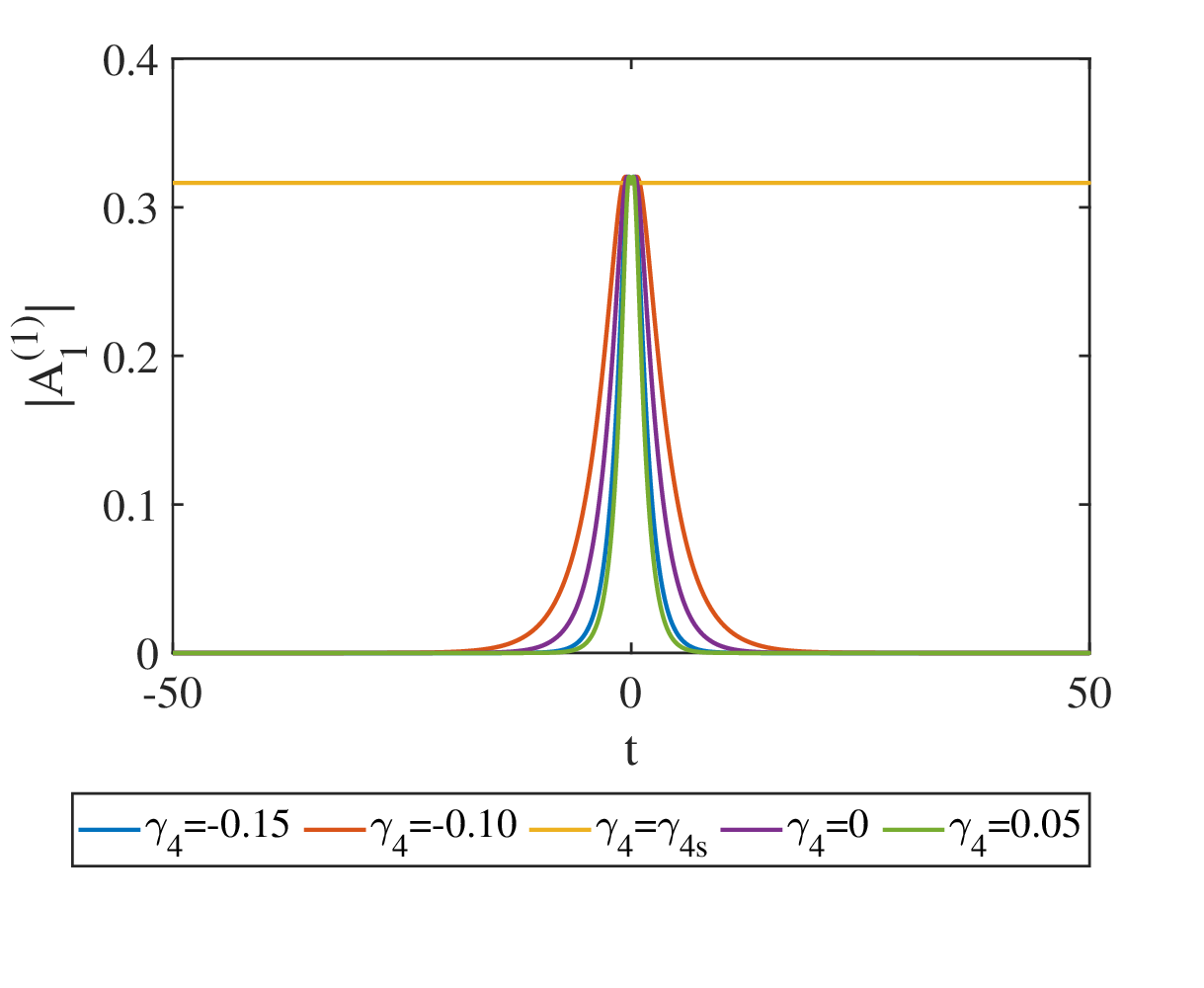}}~\\

\begin{minipage}{\columnwidth}
\setlength{\parindent}{0pt}
\setlength{\parskip}{0pt}
\justifying
\small
\textbf{Figure 5.} (Color online) Higher-order-induced modification of the negative second-order sideband spectra. (a),(b) Spectral differences $\Delta A_{1}=|A_{1}(\gamma_4,t)|-|A_{1}(0,t)|
$ for the degenerate and nondegenerate vector ABs, respectively; the vertical dashed lines mark $\gamma_{4s}$. (c),(d) Corresponding temporal evolutions of the sideband amplitudes for several values of $\gamma_4$. The parameters are the same as those used for the corresponding vector ABs in Fig.3.
\end{minipage}
\end{figure}
This quantity can exhibit a pronounced sign-changing structure in the $(\gamma_4,t)$ plane, as shown in Figs.5(a)-(b). This indicates that the fourth-order effect is responsible for redistributing the spectral evolution in time, creating enhanced and suppressed regions on either side of the critical parameter. The corresponding temporal traces in Figs.5(c)-(d) provide a complementary view of the same effect. For different values of $\gamma_4$, the characteristic extrema occur at markedly different times, while the overall profile retains a similar form. As the fourth-order coefficient approaches the critical value, the spectral response is pushed to progressively larger time scales. The expression of the critical high-order parameter is
\begin{equation}
{\gamma _{4s}} = \frac{1}{{4\left( {{\rm{3}}{{\rm{X}}^2} - {{\rm{Y}}^2}} \right) + {\omega ^2} - 16{a^2}}}.
\end{equation}
At this point, the reduced variable $\Gamma=\omega {\rm Z}t$ approaches zero for any finite $t$. This interpretation is further supported by the spectral sensitivity maps in Figs.6(a)-(b), where $
\frac{\partial |A_{1}|}{\partial \gamma_4}
$ is plotted as a function of $\gamma_4$ and $t$. A strong enhancement of the derivative appears in the vicinity of $\gamma_{4s}$, demonstrating that the spectral dynamics become highly sensitive to small variations of the fourth-order coefficient near the critical point. Moreover, the change of sign across the dashed line is consistent with the sign reversal of ${\rm Z}$. This flips the direction of evolution in the reduced coordinate $\Gamma$, while $|{\rm Z}|$ controls the corresponding rate. The divergence predicted by this relation is clearly seen in Figs.6(c) and 6(d). As $\gamma_4$ approaches $\gamma_{4s}$ from either side, the numerically extracted peak times increase sharply. The close agreement between the analytical prediction and numerical results confirms that the spectral slowing originates from the vanishing of the effective evolution rate rather than from a qualitative change of the underlying spectral profile. A further test of this scaling is provided in Fig.7. Let $\Gamma_*$ denote the value of the reduced localization variable $|\Gamma|$ at which the selected spectral amplitude reaches its characteristic peak. According to the analytical relation above, the quantity
\begin{equation}
|\omega {\rm Z}|t_{\rm peak}
\end{equation}
should approach the constant $\Gamma_*$ independently of $\gamma_4$. The numerical data in Fig.7 remain close to the theoretically predicted horizontal level over a broad parameter range, thereby providing direct evidence for the scaling law
\begin{equation}
t_{\rm peak}\propto |\omega {\rm Z}|^{-1}.
\end{equation}
These results indicate that the fourth-order term acts primarily as an effective control of the intrinsic spectral time scale. This control is governed by the single factor ${\rm Z}(\gamma_4)$. It shows that the apparently different spectral evolutions may be collapsed onto a common reduced temporal variable, which is examined in the next subsection.
\begin{figure}[!htbp]
\captionsetup[subfloat]{labelfont=bf,font=normalsize}
\centering

\subfloat[]{\includegraphics[width=0.48\columnwidth]{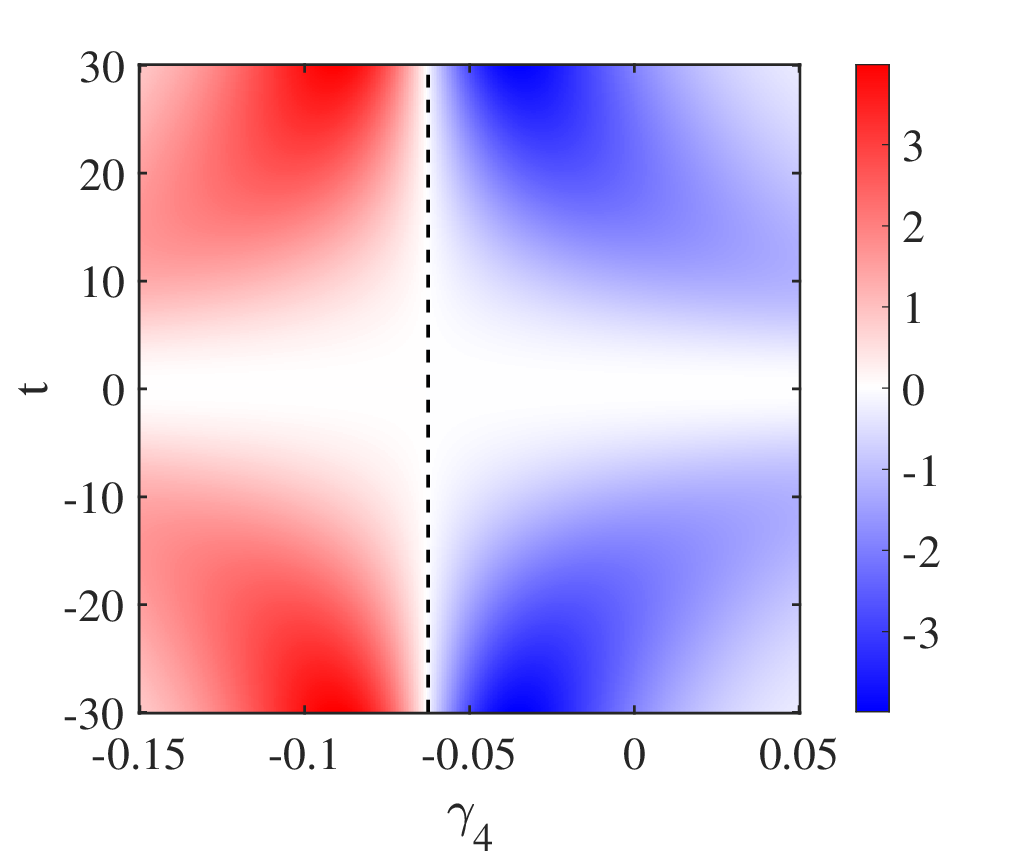}}~
\subfloat[]{\includegraphics[width=0.48\columnwidth]{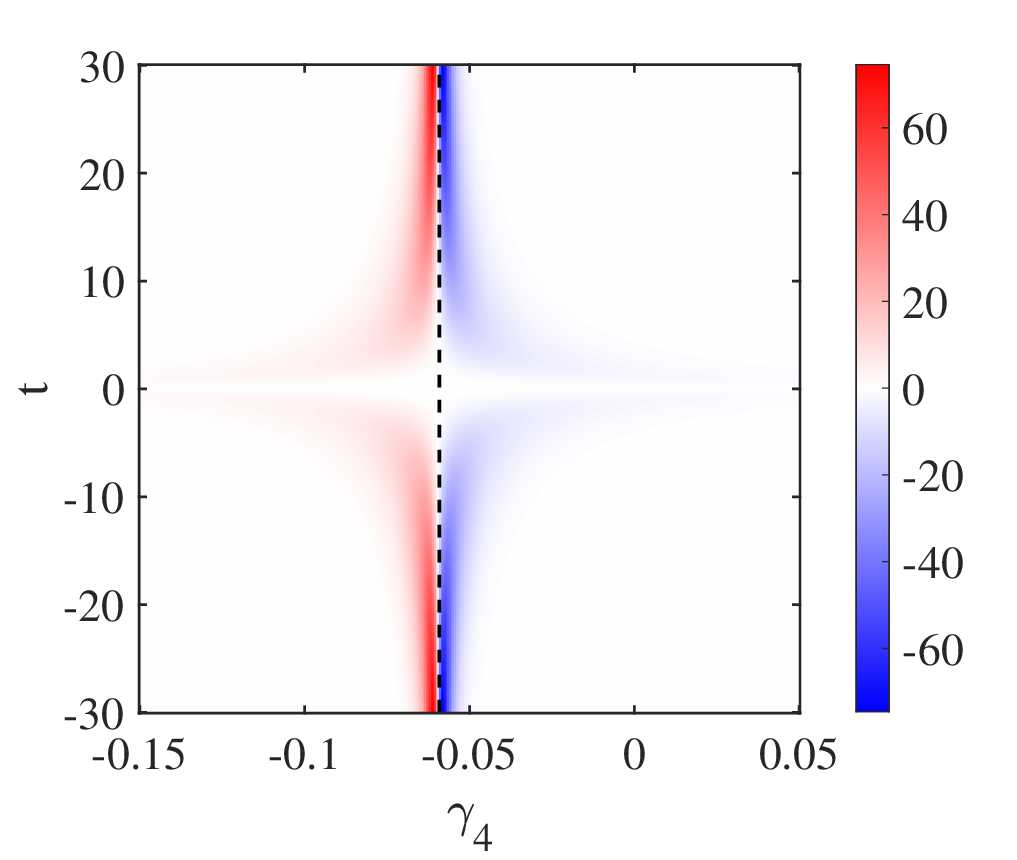}}~\\
\subfloat[]{\includegraphics[width=0.48\columnwidth]{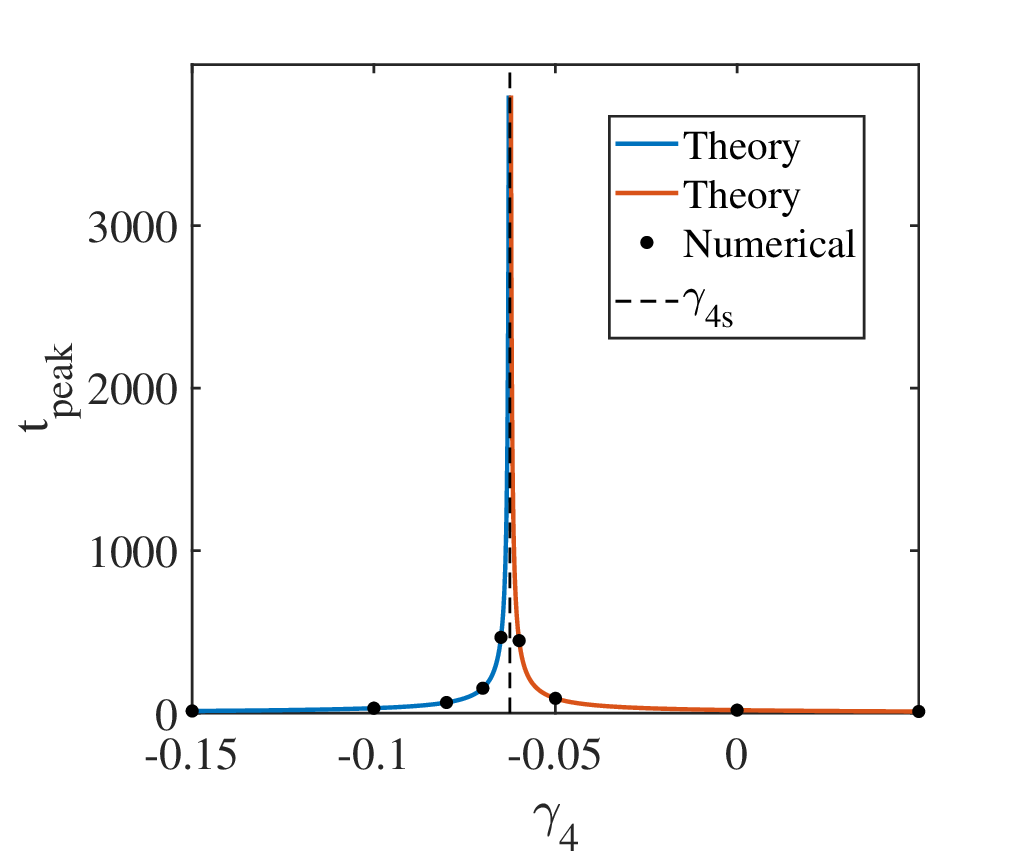}}~
\subfloat[]{\includegraphics[width=0.48\columnwidth]{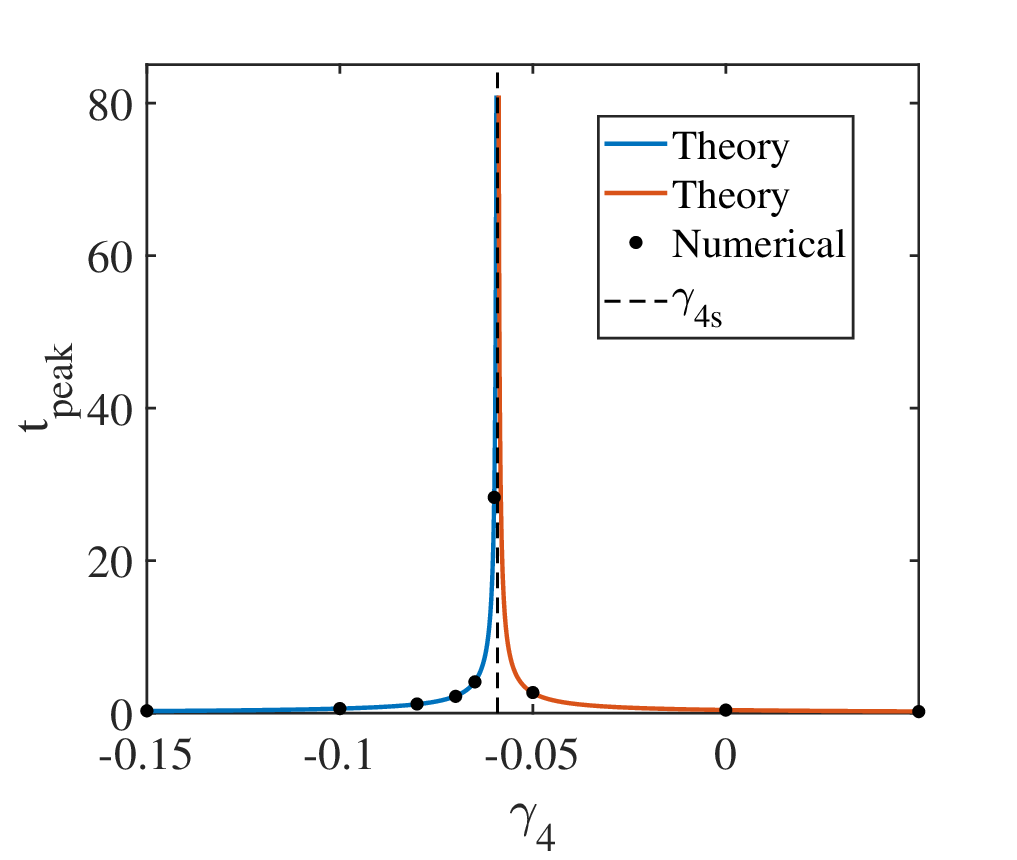}}~\\

\begin{minipage}{\columnwidth}
\setlength{\parindent}{0pt}
\setlength{\parskip}{0pt}
\justifying
\small
\textbf{Figure 6.} (Color online) Critical spectral sensitivity and peak-time divergence induced by the fourth-order effect. (a),(b) Distributions of the spectral sensitivity $
\frac{\partial |A_{1}|}{\partial \gamma_4}
$ on the $(\gamma_4,t)$ plane for the degenerate and nondegenerate vector ABs, respectively. The dashed lines indicate the critical value $\gamma_{4s}$. (c),(d) Peak time $t_{\rm peak}$ as a function of $\gamma_4$. Solid curves denote the analytical prediction, black symbols represent the numerical results, and the dashed vertical lines mark $\gamma_{4s}$. The divergence of $t_{\rm peak}$ near the critical point confirms the critical slowing of the spectral dynamics. The parameters are the same as those used for the corresponding vector ABs in Fig.3.
\end{minipage}
\end{figure}

\begin{figure}[!htbp]
\captionsetup[subfloat]{labelfont=bf,font=normalsize}
\centering

\subfloat[]{\includegraphics[width=0.48\columnwidth]{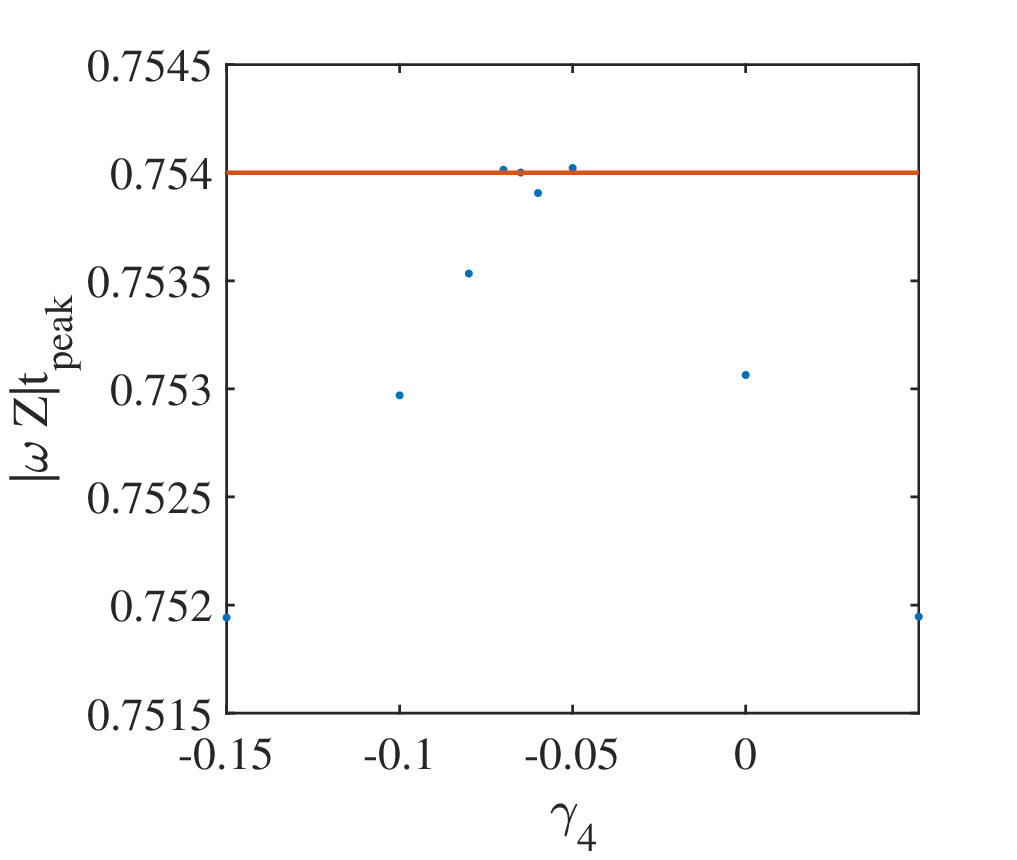}}~
\subfloat[]{\includegraphics[width=0.48\columnwidth]{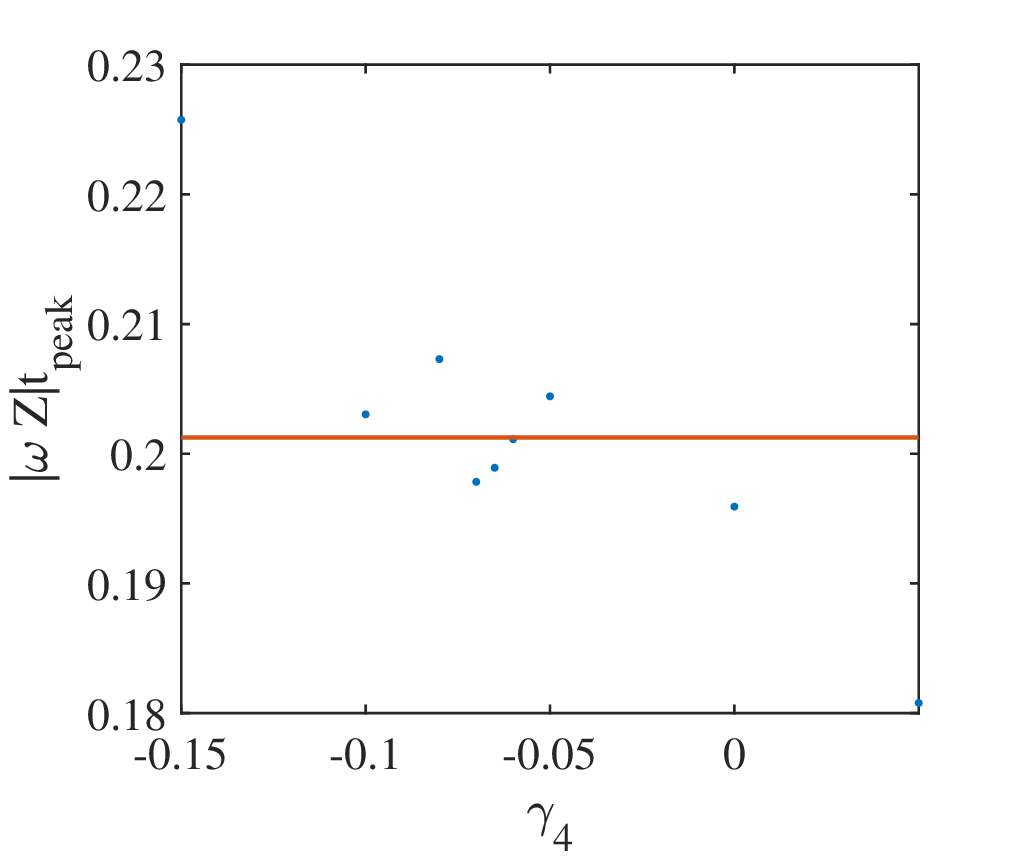}}~\\
\subfloat[]{\includegraphics[width=0.48\columnwidth]{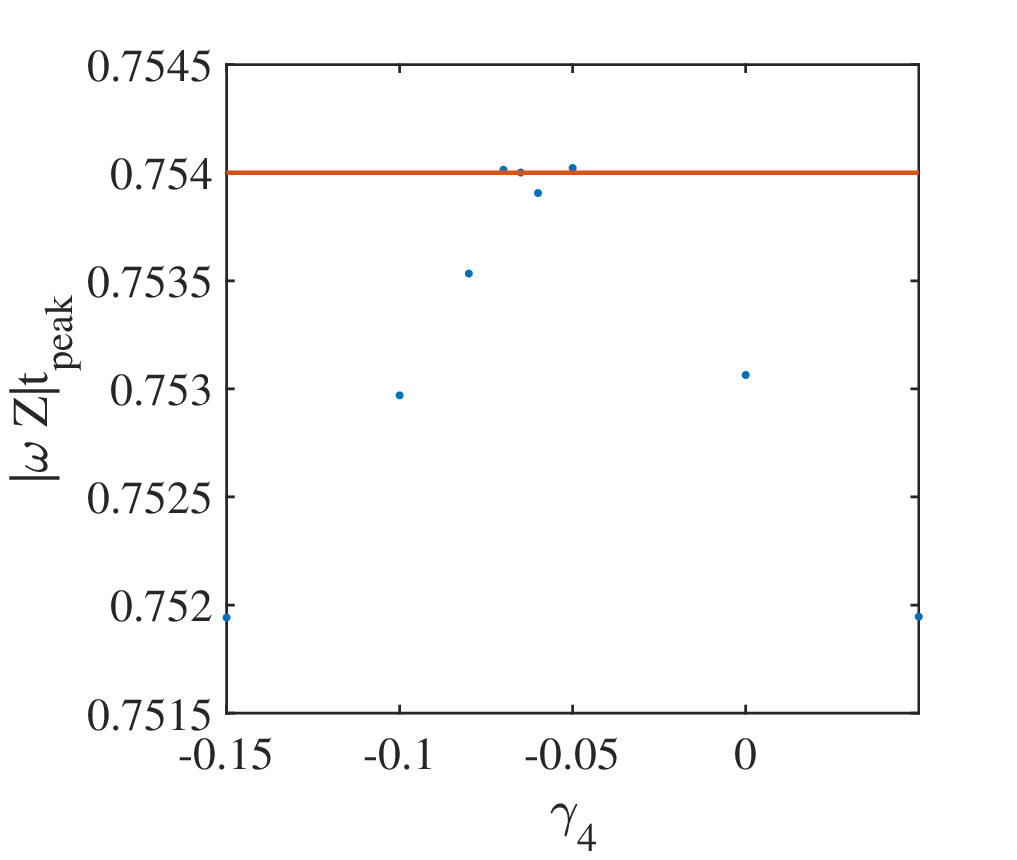}}~
\subfloat[]{\includegraphics[width=0.48\columnwidth]{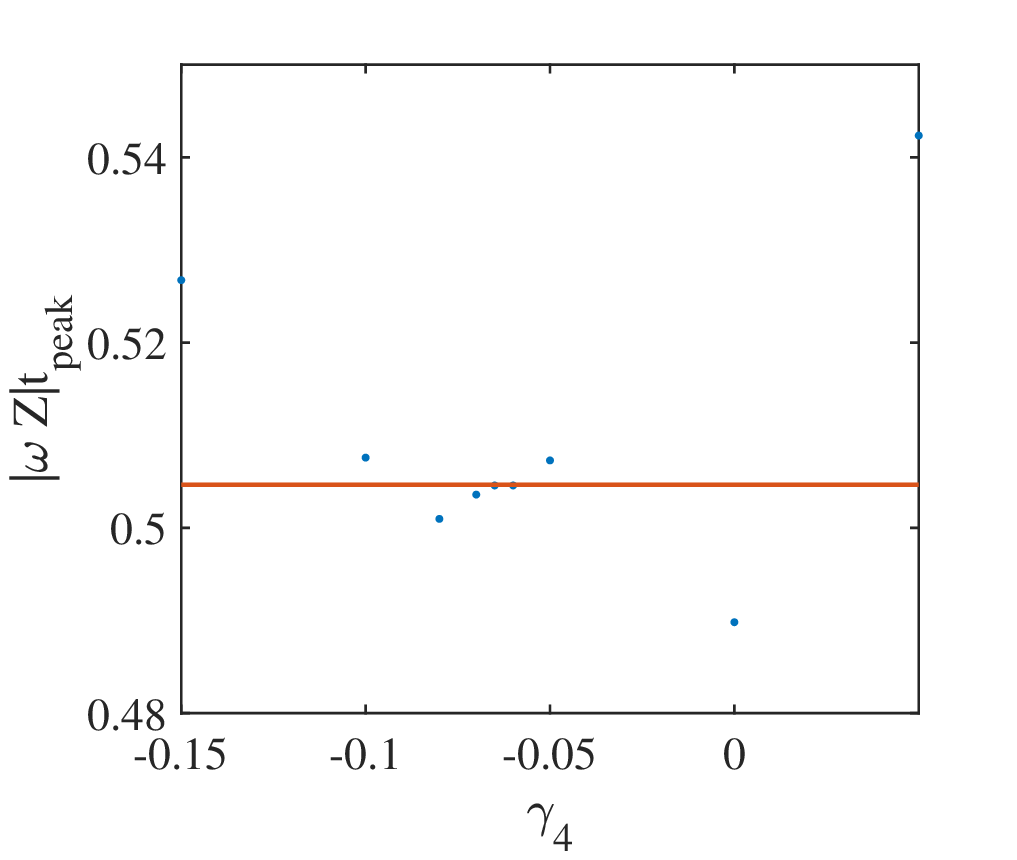}}~\\

\begin{minipage}{\columnwidth}
\setlength{\parindent}{0pt}
\setlength{\parskip}{0pt}
\justifying
\small
\textbf{Figure 7.} (Color online) Verification of the critical peak-time scaling for the representative spectral modes considered above. The left column shows the degenerate vector ABs, while the right column shows the nondegenerate vector ABs. The symbols show the numerically extracted values of the rescaled peak time $|\omega {\rm Z}|t_{\rm peak}$, while the horizontal solid lines denote the corresponding theoretical values ${\Gamma _ * }$. The parameters are the same as those used for the corresponding vector ABs in Fig.3.
\end{minipage}
\end{figure}

\subsection*{C. Universal spectral scaling and collapse}

The inverse-$|{\rm Z}|$ scaling of the characteristic peak time obtained above indicates that the fourth-order coefficient does not introduce an independent temporal scale into the spectral dynamics. Instead, its principal effect is to renormalize the physical evolution time through the factor ${\rm Z}(\gamma_4)$. This observation motivates the introduction of the reduced time variable
\begin{equation}
\tau=|\omega {\rm Z}|t.
\end{equation}
In terms of $\tau$, the explicit dependence of the spectral amplitudes on the fourth-order coefficient can be largely absorbed into a rescaling of the temporal coordinate. For a fixed spectral branch and fixed background parameters, the remaining quantities entering the Fourier coefficients are independent of the physical time scale generated by ${\rm Z}$. Introducing
\begin{equation}
s_{\rm Z}=\operatorname{sgn}({\omega \rm Z}),
\end{equation}
one has $ \Gamma=s_{\rm Z}\tau $. The sign of ${\rm Z}$ determines the direction of evolution in the reduced coordinate, whereas its magnitude determines only how rapidly this reduced evolution is traversed in the physical time $t$. In addition, for the reduced spectral-evolution function $A_n^{(j)}(\tau)$, $\tau=|\omega {\rm Z}|t$, the fourth-order coefficient no longer appears as an independent dynamical variable once the evolution is expressed in terms of $\tau$. As depicted in Fig.8, the spectra obtained for different values of $\gamma_4$ collapse onto a common master curve within the same breather branch.  This collapse demonstrates that the variation of $\gamma_4$ primarily changes the rate at which the spectral trajectory is traversed rather than the underlying trajectory itself.

The collapse is observed for both degenerate and nondegenerate vector ABs. Nevertheless, this universality should not be interpreted as implying that the two classes possess identical spectra. Their reduced master curves generally remain different because the degenerate and nondegenerate states are characterized by different intrinsic spectral structures. In particular, the component-sideband symmetry
\begin{equation}
|A_n^{(1)}|=|A_{-n}^{(2)}|
\end{equation}
remains a characteristic feature of the degenerate branch, whereas this symmetry is broken for the nondegenerate branch. The universal collapse provides a stronger result than the peak-time scaling alone. The relation $
t_{\rm peak}\propto |\omega {\rm Z}|^{-1}$ characterizes only one representative temporal feature of the spectrum, whereas the collapse in Fig.8 demonstrates that the entire spectral-evolution profile is governed by the same reduced time scale. In this sense, the fourth-order coefficient acts as an effective temporal dilation parameter for the physical spectrum.
\begin{figure}[!htbp]
\captionsetup[subfloat]{labelfont=bf,font=normalsize}
\centering

\subfloat[]{\includegraphics[width=0.48\columnwidth]{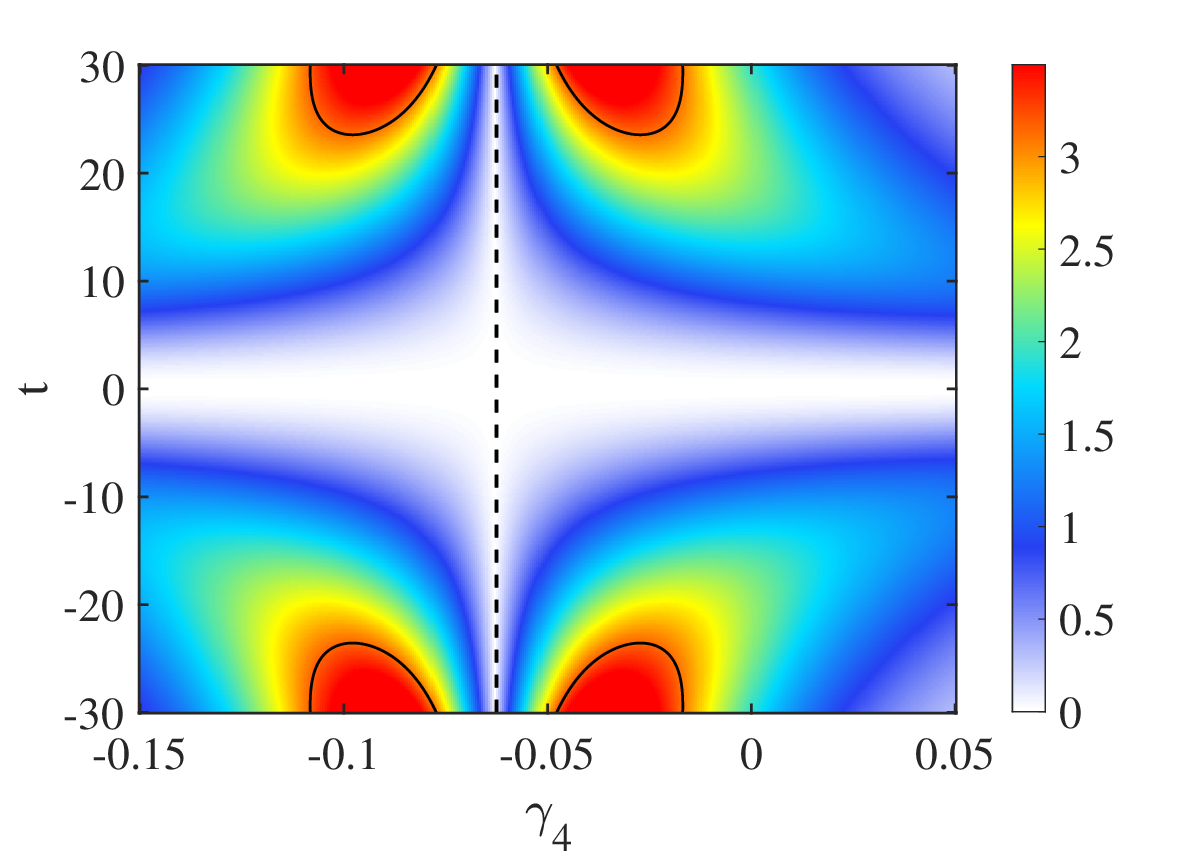}}~
\subfloat[]{\includegraphics[width=0.48\columnwidth]{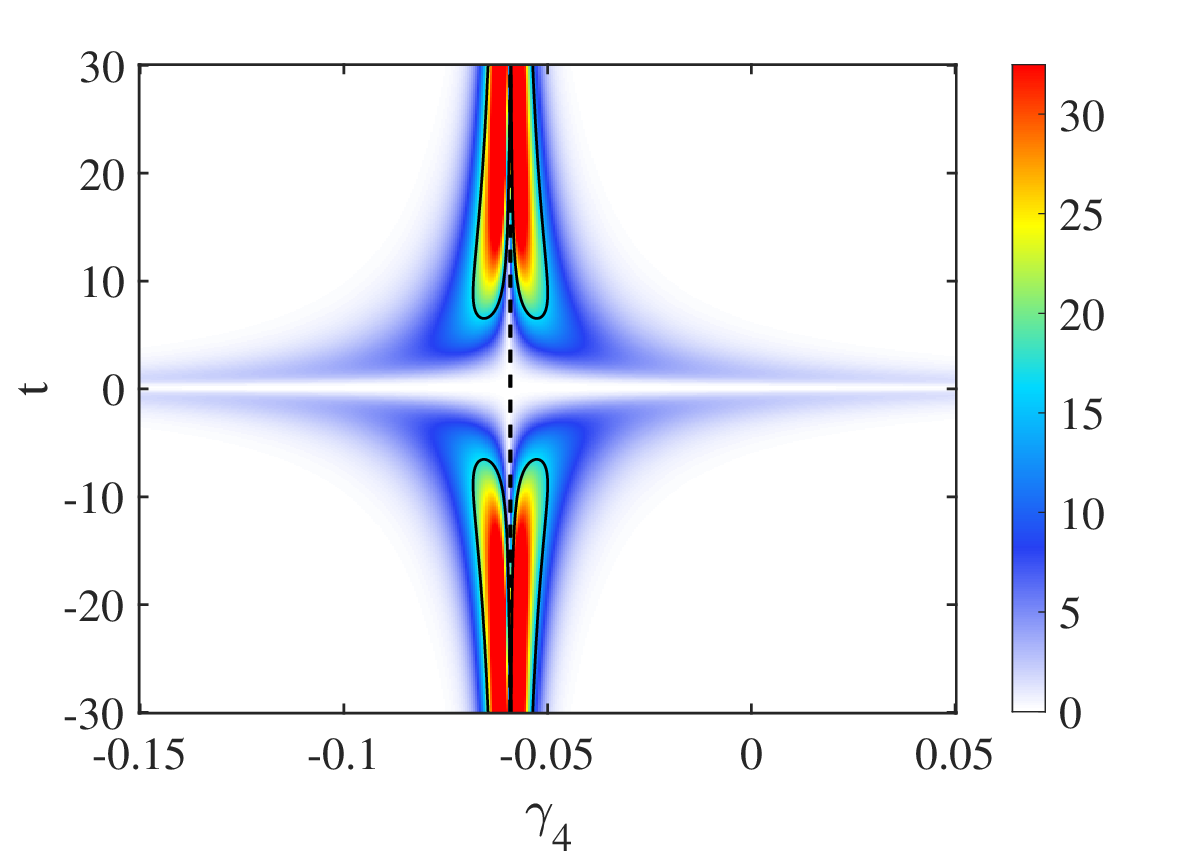}}~\\
\subfloat[]{\includegraphics[width=0.48\columnwidth]{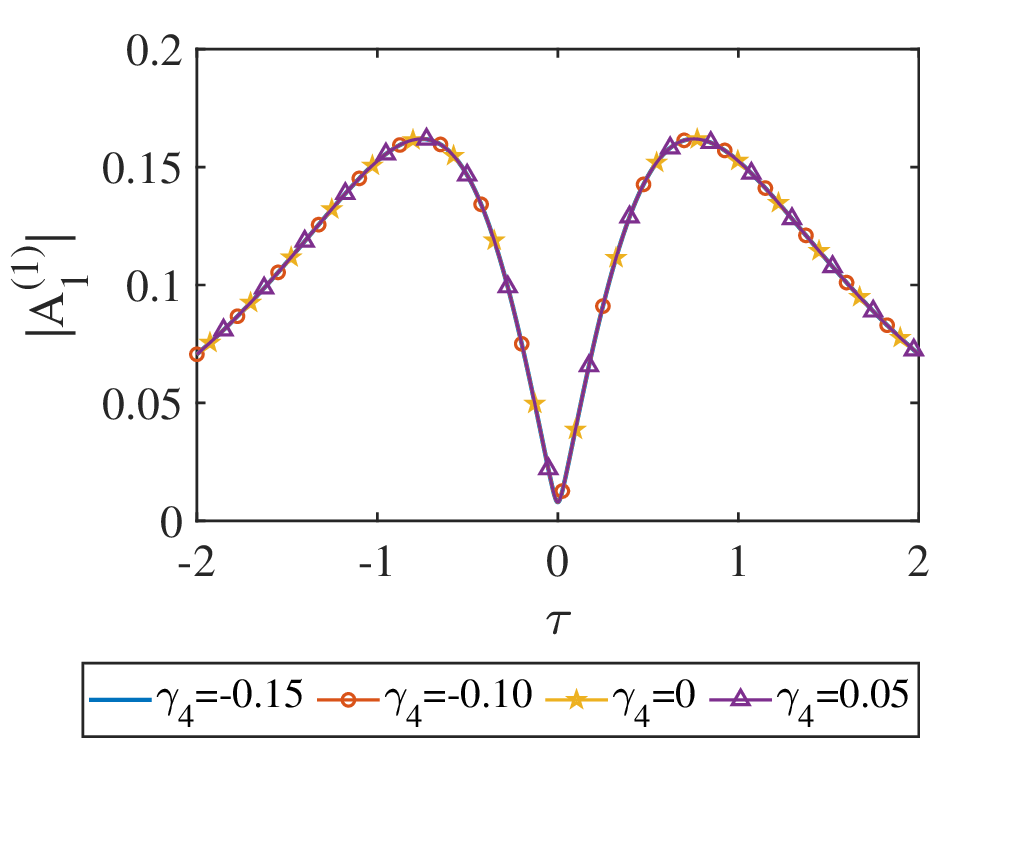}}~
\subfloat[]{\includegraphics[width=0.48\columnwidth]{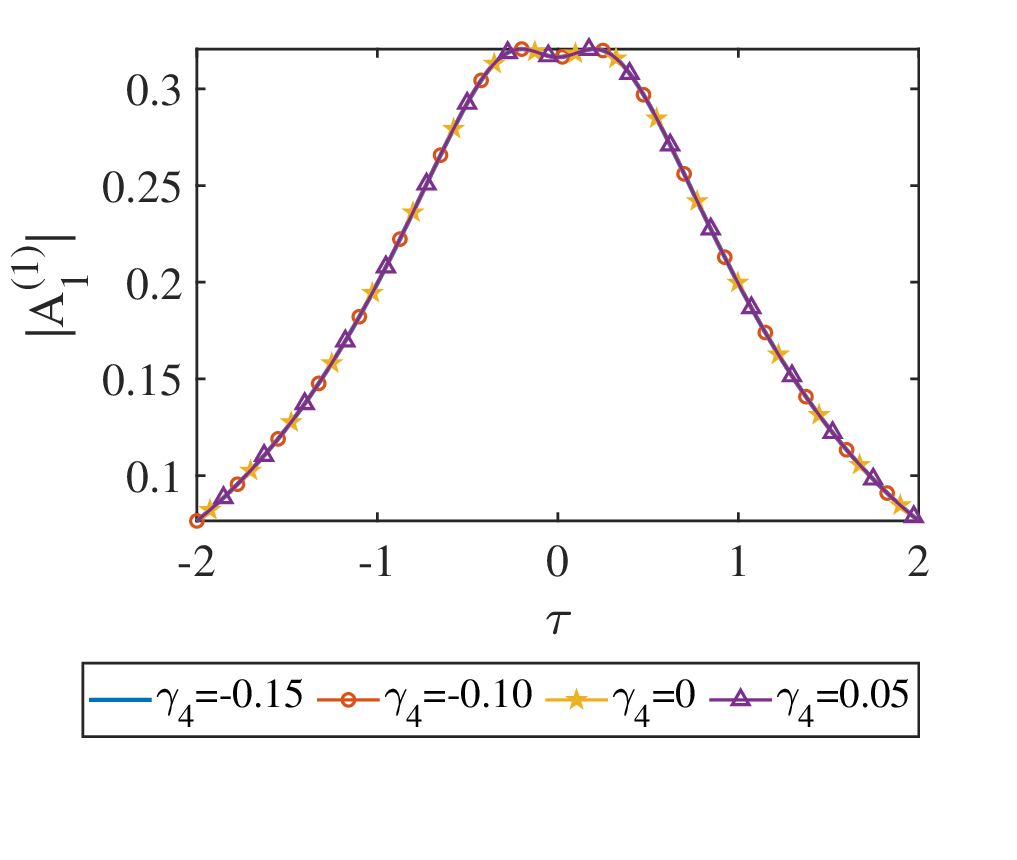}}~\\

\begin{minipage}{\columnwidth}
\setlength{\parindent}{0pt}
\setlength{\parskip}{0pt}
\justifying
\small
\textbf{Figure 8.} (Color online) Universal spectral scaling of the degenerate and nondegenerate vector ABs. The left and right columns correspond to the degenerate and nondegenerate cases, respectively. (a),(b) Spectral sensitivity $S_{\gamma_4}=\left|\frac{\partial A_{1}}{\partial\gamma_4}\right|$
on the $(\gamma_4,t)$ plane; the vertical dashed lines indicate the critical fourth-order coefficient $\gamma_{4s}$. (c),(d) Evolution of the representative spectral amplitude for different values of $\gamma_4$ as a function of the rescaled time $\tau=|\omega {\rm Z}|t$. The parameters are the same as those used for the corresponding vector ABs in Fig.3.
\end{minipage}
\end{figure}
\section{Conclusions}
In this work, we have investigated the degenerate and nondegenerate vector ABs of the focusing vector Lakshmanan-Porsezian-Daniel equation and their higher-order spectral dynamics. Starting from the plane-wave background and the associated Lax pair Eq.\eqref{Lax}, the vector breather solutions were constructed through the Darboux transformation. Under the symmetric background $a_1=a_2=a$ and $b_1=-b_2=\beta$, the paired characteristic roots and the corresponding breather branches were analyzed, which provide the basis for distinguishing degenerate and nondegenerate structures.

For the analysis of degenerate structures, we adopted a wave-mode analysis of the spectral roots. The vector ABs are degenerate when the periodic and localized components of the two constituents coincide, i.e., under the condition ${\chi _r} + {\chi '_r} = 0$; otherwise, it is nondegenerate. This classification is consistent with the earlier criterion based on the critical relative wavenumber and, more importantly, reveals the intrinsic modes of the two components. A result is that the two components develop nearly identical profiles in the degenerate regime, whereas nondegenerate breathers exhibit dissimilar component shapes. This modal picture clarifies that the distinction between degenerate and nondegenerate vector ABs is not merely a parameter-space classification, but is directly associated with the internal organization of the constituent wave modes.

The physical spectra were then derived analytically by means of a Fourier-series expansion. The resulting discrete spectral amplitudes reveal a characteristic component-sideband symmetry in the degenerate regime, namely, $|A_n^{(1)}|=|A_{-n}^{(2)}|,
$ while this mirror correspondence is broken in the nondegenerate regime. The role of the fourth-order coefficient $\gamma_4$ was further examined through the effective evolution factor ${\rm Z}(\gamma_4)$, which enters the localized variable as $\Gamma=\omega{\rm Z} t.$ The results show that the fourth-order contribution primarily controls the temporal scale of the spectral evolution rather than changing the intrinsic degenerate-nondegenerate classification. As ${\rm Z}$ approaches zero at the critical value $\gamma_{4s}$, the spectral dynamics exhibit a pronounced slowing accompanied by enhanced sensitivity to $\gamma_4$. The characteristic peak time obeys the scaling relation $
t_{\rm peak}\propto \frac{1}{|\omega{\rm Z}|},$ and therefore diverges as $\gamma_4\rightarrow\gamma_{4s}$. Numerical results agree well with the analytical prediction and confirm the corresponding critical scaling law. Finally, by introducing the rescaled time $
\tau=|\omega{\rm Z}|t,
$ the spectral evolutions obtained for different values of $\gamma_4$ collapse onto common master curves within the same breather branch. This universal collapse demonstrates that the apparently different higher-order spectral evolutions are governed by a common intrinsic temporal scale. The degenerate and nondegenerate branches retain their distinct spectral structures, while the fourth-order term acts predominantly as an effective temporal dilation of their spectral dynamics.

Taken together, the present results establish a unified picture linking modal degeneracy, spectral symmetry, higher-order spectral control and universal temporal scaling in vector ABs. In particular, the paper provides a spectral characterization of higher-order vector breathers beyond their conventional spatiotemporal profiles. These findings may be useful for understanding and controlling higher-order modulation-instability dynamics in multicomponent nonlinear-wave systems. Future studies may explore whether the critical spectral scaling and temporal-collapse mechanism persists for higher-order breathers, superregular breathers, and rogue-wave limits. Multiple interacting modes may introduce additional characteristic time scales. In addition, the robustness of the predicted critical slowing and spectral collapse against weak perturbations and experimentally relevant conditions deserves further investigation.

\section*{Acknowledgements}
\hspace{0.3cm}
This work is supported by the National Natural Science Foundation of China (No. 12371256), the Fundamental Research Program of Shanxi Province of China (No. 202403021211002), the 22st Graduate Science and Technology Project of North University of China (No. 20252145).


\section*{Appendix: Analytical physical spectrum}
\hspace{0.3cm}
In this Appendix, we give the essential derivation of the analytical
Fourier coefficients used in Sec.III. Starting from Eq.\eqref{DB-huxi}, we write
the vector ABs as
\begin{equation}
q_j^{[1]}(x,t)=\rho_j q_j^{[0]}(x,t)F_j(x,t),
\qquad j=1,2,
\label{A1}
\end{equation}
with
\begin{equation}
F_j(x,t)=
\frac{\cosh(\Gamma+{\rm i}\delta_j)+\varpi\cos(\Lambda+{\rm i}\gamma_j)}
{\cosh\Gamma+\varpi\cos\Lambda}.
\label{A2}
\end{equation}
Since the plane-wave factor
$q_j^{[0]}=a_j {\rm e}^{{\rm i}(b_jx+h_jt)}$ only shifts the spectral center by
$b_j$, the discrete sideband amplitudes are determined by the Fourier
expansion of $F_j$. Let
\begin{equation}
C=\cosh\Gamma,~
B_j=\cosh(\Gamma+{\rm i}\delta_j),~
\Delta=\sqrt{C^2-\varpi^2}.
\label{A3}
\end{equation}
The reciprocal denominator admits the Fourier expansion
\begin{equation}
\frac{1}{C+\varpi\cos\Lambda}
=
\sum_{n=-\infty}^{\infty}c_n {\rm e}^{{\rm i}n\Lambda},
\label{A4}
\end{equation}
where
\begin{equation}
c_n=\frac{r^{|n|}}{\Delta},
\qquad
r=-\frac{\varpi}{C+\Delta},
\qquad |r|<1.
\label{A5}
\end{equation}
Eq.\eqref{A4} follows, for example, by introducing
$z={\rm e}^{{\rm i}\Lambda}$ and evaluating the pole inside the unit circle. The numerator of Eq.\eqref{A2} can be written as
\begin{equation}
B_j+\varpi\cos(\Lambda+{\rm i}\gamma_j)
=
B_j+
\frac{\varpi}{2}{\rm e}^{-\gamma_j}{\rm e}^{{\rm i}\Lambda}
+
\frac{\varpi}{2}{\rm e}^{\gamma_j}{\rm e}^{-{\rm i}\Lambda}.
\label{A6}
\end{equation}
Multiplying Eqs.\eqref{A4} and \eqref{A6} and collecting equal
harmonics gives
\begin{equation}
F_j(x,t)
=
\sum_{n=-\infty}^{\infty}
A_n^{(j)}(t){\rm e}^{{\rm i}n\Lambda},
\label{A7}
\end{equation}
with
\begin{equation}
A_n^{(j)}
=
B_jc_n
+
\frac{\varpi}{2}{\rm e}^{-\gamma_j}c_{n-1}
+
\frac{\varpi}{2}{\rm e}^{\gamma_j}c_{n+1}.
\label{A8}
\end{equation}
Eq.\eqref{A8} is the analytical physical-spectrum formula used
throughout Sec.III.

For $n\geq1$, Eq.\eqref{A8} may also be written as
\begin{align}
A_n^{(j)}
&=
\frac{r^{n-1}}{\Delta}
\left[
B_jr+
\frac{\varpi}{2}
\left(
{\rm e}^{-\gamma_j}+{\rm e}^{\gamma_j}r^2
\right)
\right],
\nonumber\\
A_{-n}^{(j)}
&=
\frac{r^{n-1}}{\Delta}
\left[
B_jr+
\frac{\varpi}{2}
\left(
{\rm e}^{\gamma_j}+{\rm e}^{-\gamma_j}r^2
\right)
\right].
\label{A9}
\end{align}
Thus, the positive and negative sidebands are generally asymmetric
when $\gamma_j\neq0$, while both sides have the same geometric decay
factor $|r|$ with increasing sideband order. Finally, since
\begin{equation}
\Lambda=\omega x+\omega \Re t+\Lambda_0,
\qquad
\Lambda_0=
\arg\left(
\frac{2\chi_i}{2\chi_i-{\rm i}\omega}
\right),
\label{A10}
\end{equation}
the $n$-th Fourier harmonic of the full field is located at
\begin{equation}
k_{j,n}=b_j+n\omega.
\label{A11}
\end{equation}
Hence $n=0$ denotes the carrier, $n=\pm1$ the first-order sidebands,
and $n=\pm2$ the second-order sidebands. For the equal-amplitude
background used in the main text, the combined spectral amplitude is
\begin{equation}
|A_n|=
\sqrt{|A_n^{(1)}|^2+|A_n^{(2)}|^2
}.
\label{A12}
\end{equation}

\bibliography{apssamp}

\end{document}